\documentclass[aps,prb,twocolumn,superscriptaddress,floatfix,longbibliography]{revtex4-2}
\usepackage{graphicx}
\usepackage{amsmath,amssymb}
\usepackage{bm}
\usepackage{dcolumn}
\usepackage{xcolor}
\usepackage{hyperref}
\newcolumntype{d}{D{.}{.}{-1}}
\newcommand{\ET}{\mathrm{ET}}
\newcommand{\kET}[1]{$\kappa$-(ET)$_2$#1}
\graphicspath{{figures/}}

\begin{document}

\title{Anion screening in first-principles effective models of $\kappa$-(ET)$_2X$:\\
bond dependence and exclusion-scheme dependence in constrained RPA}

\author{Kazuyoshi Yoshimi}
\affiliation{Institute for Solid State Physics, University of Tokyo, Kashiwa, Chiba 277-8581, Japan}
\author{Takashi Koretsune}
\affiliation{Department of Physics, Tohoku University, Sendai 980-8578, Japan}
\affiliation{International Quantum Materials Center (Q$^2$), Advanced Institute for Materials Research (WPI-AIMR), Tohoku University, Sendai, Japan}

\date{\today}

\begin{abstract}

First-principles effective Hamiltonians provide a microscopic basis for investigating correlated electronic states in molecular conductors.
However, when the target bands are entangled with other electronic states, the polarization to be excluded in the constrained random-phase approximation (cRPA) becomes ambiguous.
In \kET{$X$} (ET = BEDT-TTF) with $X$ = Cu[N(CN)$_2$]Cl and Cu[N(CN)$_2$]Br, the anion bands overlap and hybridize with the molecular bands.
By varying the cRPA target space within a fixed Wannier basis, we examine the anion-related screening under two polarization-exclusion prescriptions.
Both yield a similar bond-dependent pattern, with a larger fractional reduction of the intra-dimer than of the on-site Coulomb interaction, but the magnitude differs substantially.
Under the computational conditions employed, the ET on-site interaction is reduced by about 11\,\% with band selection and 21--22\,\% with probability-weighted exclusion, whereas the direct exchange couplings change by only a few percent.
A Wannier polarization model attributes most of this difference to residual self-screening among the antibonding ET bands, whose average anion character is only 4--5\,\%, and shows that this contribution also depends on the numerical broadening.
 The exclusion-scheme dependence of effective interactions should therefore be examined even in molecular conductors with weakly hybridized target bands.
We also provide dimer and monomer model parameters for ten crystal structures of four salts.
\end{abstract}

\maketitle

\section{Introduction}
\label{sec:intro}

Low-energy effective Hamiltonians are widely used to investigate the properties of strongly correlated electron systems.
In constructing such Hamiltonians, it is important to retain the relevant electronic degrees of freedom while incorporating the screening effects of the remaining states.
Wannier-based downfolding of first-principles electronic structures, combined with the constrained random-phase approximation (cRPA), provides a systematic route to such models~\cite{Aryasetiawan2004,Miyake2009}.
The resulting interaction parameters depend not only on the underlying electronic structure but also on how the target subspace is defined and which polarization channels are excluded from screening.
Understanding this dependence is important for connecting microscopic electronic structures to the collective phenomena of correlated materials.

For molecular conductors, ab initio extended Hubbard models with cRPA interactions have been derived for several families of compounds~\cite{Misawa2020,Yoshimi2021,Ido2022,Yoshimi2023,Ohki2022,Ohki2023,Kawamura2024,Itoi2024}.
Combined with many-body methods such as exact diagonalization and variational Monte Carlo, these models have accounted for several experimentally observed trends in magnetic and charge ordering~\cite{Misawa2020,Yoshimi2021,Ido2022,Yoshimi2023,Ohki2023,Itoi2024}.
Among these materials, the layered organic salts \kET{$X$} exhibit a variety of correlated electronic states in the vicinity of the Mott transition. Representative examples include the quantum spin-liquid candidate $X$ = Cu$_2$(CN)$_3$, the antiferromagnetic insulator $X$ = Cu[N(CN)$_2$]Cl, and the superconducting salts $X$ = Cu[N(CN)$_2$]Br and Cu(NCS)$_2$~\cite{Kanoda2011,Powell2011}. 
The ET molecules form dimers arranged on an anisotropic triangular lattice. Their electronic structures are commonly described by either a half-filled dimer Hubbard model~\cite{Kino1996} or a quarter-filled monomer extended Hubbard model in the hole representation.

For these organic salts, hopping parameters have been systematically derived from density-functional theory (DFT) and Wannier functions~\cite{Kandpal2009,Jeschke2012,Koretsune2014,Guterding2016,Jacko2020}, while cRPA provides estimates of the screened Coulomb interactions. 
Previous studies have shown that the derived interactions depend appreciably on which polarization channels are included in the screening. For example, conventional cRPA calculations give dimer on-site interactions of 0.83--0.85~eV for the NCS and Cu$_2$(CN)$_3$ salts~\cite{Nakamura2009}, whereas dimensional downfolding, which additionally incorporates screening by neighboring ET layers into a single-layer effective model, yields 0.64~eV for the NCS salt~\cite{Nakamura2010,Nakamura2012,Shinaoka2012}. 
On the other hand, interaction parameters calculated for isolated molecules and dimers vary relatively little among the $\kappa$ salts~\cite{ScrivenPowell2009JCP,ScrivenPowell2009PRB}, suggesting that the crystal environment plays an important role in determining the screened interactions.

The choice of anion is an important means of tuning the electronic properties of molecular conductors. However, how low-energy anion-related polarization affects the effective interactions within the conducting ET layers remains less well understood. More broadly, quantitative uncertainties remain in connecting first-principles effective models to experimentally observed electronic states. For example, the ab initio dimer model of the NCS salt lies on the insulating side of the Mott transition~\cite{Shinaoka2012}, and some mean-field studies employ reduced interaction strengths~\cite{Ohki2022,Kawamura2024}. These observations motivate a closer examination of how screened interactions depend on the treatment of electronic polarization in the downfolding procedure.

An additional difficulty arises when the electronic bands
defining the low-energy model are entangled with other bands.
If the target bands are isolated, the polarization to be
excluded in cRPA can be specified relatively unambiguously.
For entangled bands, however, the target-orbital character
may be distributed over several Bloch bands, making it
difficult to identify the target Wannier subspace with
a particular set of bands.

The weighted scheme~\cite{Sasioglu2011,Shih2012}
accounts for this mixing by assigning continuous exclusion
weights to electronic transitions without modifying the
underlying band structure.
However, this prescription can retain part of the
polarization between bands of predominantly target character,
leading to residual target-band screening~\cite{Kaltak2025spectral,Reddy2025}.
Strong hybridization can also lead to anomalously small
effective interactions~\cite{Carta2026}.
Alternatively, transitions between bands selected according
to their target-orbital character can be completely excluded.
Here, we adopt the band-selection rule of the spectral
cRPA (s-cRPA) approach~\cite{Kaltak2025spectral}.
This prescription avoids residual screening between the
selected bands but treats each hybridized Bloch state
as a whole.

Studies of transition metals and related compounds have
shown that different prescriptions can yield substantially
different effective interactions~\cite{Miyake2009,Amadon2014,Merkel2024,Reddy2025,Kaltak2025spectral}.
These issues have mainly been investigated in materials
with correlated $d$ orbitals.
In molecular conductors, the target bands may contain
only a small admixture of anion character, raising
the question of whether even such weak hybridization
can lead to substantial exclusion-scheme dependence
of the effective interactions.

In this work, we investigate this question for \kET{$X$} with $X$ = Cu[N(CN)$_2$]Cl and Cu[N(CN)$_2$]Br, where the anion bands overlap and hybridize with the molecular bands.
We construct a 16-orbital Wannier model containing eight ET and eight anion orbitals and compare the screened interactions obtained by varying the cRPA target space within a fixed Wannier basis, following the strategy used to examine ligand screening in transition-metal oxides~\cite{Vaugier2012}. 
We employ both weighted and band-selection exclusion prescriptions and analyze their differences using a Wannier polarization model. 

We find that the spatial pattern of the additional screening is similar for both prescriptions, whereas its magnitude differs substantially; the polarization model attributes most of this difference to residual screening among the weakly hybridized antibonding ET bands, which the weighted scheme retains. 
The fractional reduction of the intra-dimer interaction is larger than that of the on-site interaction, while the direct exchange couplings are comparatively insensitive to the change in target. We also derive dimer and monomer model parameters for ten crystal structures and examine their consistency in the molecular-orbital limit.

\section{Models and methods}
\label{sec:methods}

\subsection{Crystal structures and DFT}
\label{sec:dft}

\squeezetable
\begin{table*}[t]
\caption{Crystallographic parameters of the ten experimental structures used in this work. $T$ denotes the temperature of the diffraction experiment. The space groups are $P2_1$ for the NCS salt, $P2_1/c$ for the Cu$_2$(CN)$_3$ salt, and $Pnma$ for the Cl and Br salts. The lattice parameters are given in the crystallographic setting, with $b$ as the unique axis for the monoclinic salts. For the calculations of the monoclinic salts, the $b$ and $c$ axes are interchanged. Sch and Gei denote the structures reported by Schlueter and Geiser, respectively. The labels $d_8$ and $h_8$ denote deuterated and hydrogenated ET molecules, respectively.}
\label{tab:structures}
\begin{ruledtabular}
\begin{tabular}{lcddddl}
\multicolumn{1}{c}{compound} & \multicolumn{1}{c}{$T$ (K)} & \multicolumn{1}{c}{$a$ (\AA)} & \multicolumn{1}{c}{$b$ (\AA)} & \multicolumn{1}{c}{$c$ (\AA)} & \multicolumn{1}{c}{$\beta$ ($^\circ$)} & \multicolumn{1}{c}{Ref.} \\
\hline
Cu(NCS)$_2$ & 15 & 16.373 & 8.375 & 12.775 & 111.45 & \cite{Koretsune2014,Schultz1991} \\
Cu$_2$(CN)$_3$ Sch & 5 & 16.062 & 8.544 & 13.271 & 115.09 & \cite{Jeschke2012} \\
Cu$_2$(CN)$_3$ Sch & 100 & 16.075 & 8.560 & 13.268 & 114.85 & \cite{Jeschke2012} \\
Cu$_2$(CN)$_3$ Sch & 300 & 16.092 & 8.572 & 13.389 & 113.41 & \cite{Jeschke2012} \\
Cu$_2$(CN)$_3$ Gei & 300 & 16.117 & 8.586 & 13.397 & 113.42 & \cite{Koretsune2014,Geiser1991} \\
Cu[N(CN)$_2$]Cl $d_8$ & 15 & 12.864 & 29.421 & 8.376 & 90 & \cite{Koretsune2014} \\
Cu[N(CN)$_2$]Cl $d_8$ & 127 & 12.908 & 29.617 & 8.408 & 90 & \cite{Koretsune2014} \\
Cu[N(CN)$_2$]Cl $h_8$ & 15 & 12.869 & 29.433 & 8.378 & 90 & \cite{Koretsune2014} \\
Cu[N(CN)$_2$]Br $d_8$ & 20 & 12.887 & 29.514 & 8.466 & 90 & \cite{Koretsune2014} \\
Cu[N(CN)$_2$]Br $d_8$ & 127 & 12.894 & 29.652 & 8.486 & 90 & \cite{Koretsune2014} \\
\end{tabular}
\end{ruledtabular}
\end{table*}

We use the experimental crystal structures listed in
Table~\ref{tab:structures}, whose structure files are those of Ref.~\cite{Koretsune2014}: \kET{Cu(NCS)$_2$} at 15~K, \kET{Cu$_2$(CN)$_3$} at 5, 100, and 300~K (Schlueter) and 300~K (Geiser), deuterated \kET{Cu[N(CN)$_2$]Cl} at 15 and 127~K, hydrogenated \kET{Cu[N(CN)$_2$]Cl} at 15~K, and deuterated \kET{Cu[N(CN)$_2$]Br} at 20 and 127~K.
All atomic positions are taken from the original structure files without structural relaxation.
For the Cu$_2$(CN)$_3$ salt, the hydrogen atoms occupy idealized riding positions with C--H bond lengths of approximately 0.97--1.00\,\AA.

The DFT calculations are performed using Quantum ESPRESSO 7.2~\cite{Giannozzi2017} with the PBE exchange-correlation functional~\cite{Perdew1996} and SG15 optimized norm-conserving Vanderbilt pseudopotentials~\cite{Hamann2013,Schlipf2015}.
The plane-wave energy cutoffs are 70\,Ry for the wave functions and 280\,Ry for the charge density.
Methfessel--Paxton smearing with widths of 0.02\,Ry for the Cl and Br salts and 0.01\,Ry for the NCS and Cu$_2$(CN)$_3$ salts is used in the DFT calculations.
We employ $\Gamma$-centered $k$ meshes of $5\times3\times5$ for the Cl and Br salts and $3\times5\times5$ for the NCS and Cu$_2$(CN)$_3$ salts in the computational cell setting.

\subsection{Wannier functions and target subspaces}
\label{sec:wannier}

\begin{figure*}
\includegraphics[width=\textwidth]{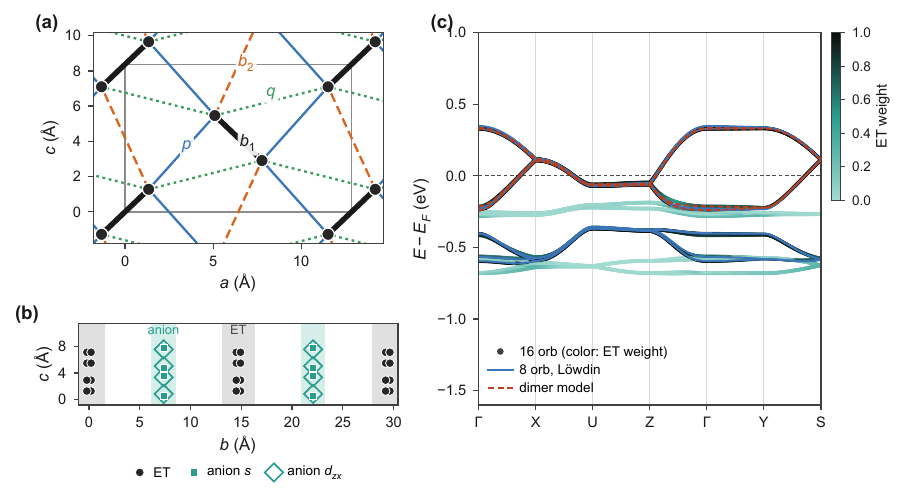}
\caption{\label{fig:structure}
(a) ET molecules of one conducting layer of \kET{Cu[N(CN)$_2$]Cl} ($d_8$, 15~K),
represented by the centers of the ET Wannier functions, projected on the $ac$
plane. The thick bond $b_1$ connects the two molecules of a dimer; $p$, $b_2$ and
$q$ are the inter-dimer bonds. The gray rectangle is the unit cell.
(b) Side view: the ET layers at $y=0$ and $y=b/2$ (gray bands) and the anion Wannier
centers ($s$-like squares and $d$-like diamonds, which share the same sites) in the
Cu[N(CN)$_2$]Cl layers between them (teal bands).
(c) Bands of the 16-orbital Wannier model (color scale: ET weight of the Bloch
state, from teal for the anion-derived to black for the ET-derived states), of the
Löwdin 8-orbital model (Appendix~\ref{app:lowdin}), and of the dimer model, for the same
structure. The anion bands form a lower group ($-0.7$ to $-0.6$~eV) overlapping the lower edge
of the bonding ET bands and an upper group ($-0.3$ to $-0.2$~eV) at the lower edge of the
antibonding ET bands, which cross $E_F$.}
\end{figure*}

Maximally localized Wannier functions~\cite{Marzari1997,Souza2001} are
constructed using RESPACK~\cite{Nakamura2021RESPACK}.
We consider the following Wannier representations and cRPA target-space
settings (Fig.~\ref{fig:structure}):

\begin{enumerate}
\item \emph{Dimer model}:
One Wannier function per ET dimer, describing the antibonding ET bands
near the Fermi level.
The model contains two orbitals per unit cell for the NCS and
Cu$_2$(CN)$_3$ salts and four orbitals for the Cl and Br salts.

\item \emph{Monomer model}:
One Wannier function per ET molecule, describing the bands derived from
the highest occupied molecular orbitals (HOMOs) of the ET molecules.
For the NCS and Cu$_2$(CN)$_3$ salts, a four-orbital Wannier basis is
constructed.
For the Cl and Br salts, the monomer model is defined using the eight
ET orbitals of the 16-orbital Wannier basis described below.

\item \emph{16-orbital model} (Cl and Br only):
A Wannier basis containing eight ET orbitals and eight anion orbitals
is constructed to describe the 16 bands between approximately
$-0.8$ and $+0.4$\,eV relative to the Fermi level.
The anion orbitals consist of two Wannier functions per
Cu[N(CN)$_2$]$X$ unit, predominantly of Cu~$s$/$X$~$p$ and
Cu $d_{zx}$ character, respectively.
All 16 orbitals define the cRPA target subspace.

\item \emph{ET-target setting} (Cl and Br only):
The same 16-orbital Wannier basis is used, but the cRPA target subspace
is restricted to the eight ET orbitals.
The excluded polarization is defined using either the weighted or
the band-selection prescription described in Sec.~\ref{sec:crpa}.
\end{enumerate}

We refer to the 16-orbital model as 16orb and distinguish
the two ET-target settings by weighted (w) and band-selection (bs)
exclusion.
The 16orb and ET-target calculations share the same Wannier functions,
hopping parameters, and bare Coulomb matrix elements, differing only
in the polarization-exclusion weights (Sec.~\ref{sec:crpa}).
We refer to the resulting change in the screened interactions as
additional screening, which does not represent the total anion
screening contribution.

For the Cl and Br salts, the anion bands overlap the bonding ET
bands [Fig.~\ref{fig:structure}(c)].
The off-diagonal Wannier spread $\Omega_{\mathrm{OD}}$ is substantially
larger for the direct eight-orbital construction than for the
16-orbital construction (65 and 6.0\,bohr$^2$, respectively,
for Cl-$d_8$ at 15\,K).
We therefore use the ET block of the 16-orbital Wannier Hamiltonian
and the corresponding ET-target interactions for the monomer model
of the Cl and Br salts.
Downfolding the anion orbitals changes the intralayer ET hopping parameters
by at most 2\,meV (Appendix~\ref{app:lowdin}).
The Wannier-interpolated bands reproduce the DFT band dispersions
in the relevant energy ranges for all ten structures
(Figs.~\ref{fig:lowdin} and \ref{fig:bandfit}).

\subsection{Constrained RPA and polarization exclusion}
\label{sec:crpa}

In the constrained random-phase approximation (cRPA), the screened
interaction is calculated as $W=[1-vP_r]^{-1}v$, where $v$ is the
bare Coulomb interaction and $P_r=P-P_t$ is the polarization
remaining after subtracting the target polarization $P_t$ from
the full polarization $P$ ($P\leq 0$ in our convention).
The target subspace and the exclusion prescription determine
which polarization processes contribute to screening.

For entangled bands, we compare two prescriptions for excluding
the target polarization.
In the weighted scheme~\cite{Sasioglu2011,Shih2012}, the fraction
of a transition $(n,\bm{k})\to(m,\bm{k}+\bm{q})$ excluded from
screening is
\begin{equation}
w^{\rm(w)}_{nm}=p_{n\bm{k}}p_{m\bm{k}+\bm{q}},
\qquad
p_{n\bm{k}}=\sum_{w\in t}
|\langle w_{\bm{k}}|\psi_{n\bm{k}}\rangle|^2,
\label{eq:weighted}
\end{equation}
where $p_{n\bm{k}}$ is the projection weight of the Bloch state
$\psi_{n\bm{k}}$ onto the target Wannier subspace, $w_{\bm{k}}$
denotes the Bloch sum of the Wannier orbital $w$, and $t$ is
the set of target Wannier orbitals.
In the band-selection scheme,
\begin{equation}
w^{\rm(bs)}_{nm}=\chi_{n\bm{k}}\chi_{m\bm{k}+\bm{q}},
\label{eq:projection}
\end{equation}
where $\chi_{n\bm{k}}=1$ for the eight bands with the largest
ET character at each $\bm{k}$, and zero otherwise.
This prescription adopts the rank-selection rule of
s-cRPA~\cite{Kaltak2025spectral}; other aspects of the method
are not examined here (Appendix~\ref{app:exclusion}).
In either prescription, each transition contributes to $P_r$
with the complementary weight $1-w_{nm}$:
\begin{equation}
P_r(\bm q)=\sum_{\bm k}\sum_{n,m}\bigl(1-w_{nm}\bigr)\,
P_{nm}(\bm k,\bm q),
\label{eq:Pr}
\end{equation}
where $P_{nm}(\bm k,\bm q)$ is the contribution of the transition
$(n,\bm k)\to(m,\bm k+\bm q)$ to the full polarization
$P=\sum_{\bm k}\sum_{n,m}P_{nm}$, a matrix in the plane-wave
basis.

We use the weighted 16orb calculation as a common reference
for the two ET-target calculations and denote the corresponding
screened interactions by $W_{16}$ and $W_{\ET}$, respectively.
 In the 16orb calculation, $1-p^{(16)}_{n\bm k}\leq1.52\,\%$, so that
the residual screening weight for transitions within the
16-band manifold is at most 3.1\,\%.
Band selection excludes transitions between the selected ET
bands completely, whereas weighted exclusion retains a fraction $1-p_{n\bm{k}}p_{m\bm{k}+\bm{q}}$ of their polarization.
We refer to this contribution as residual target-band self-screening.
Conversely, band selection treats each hybridized Bloch state
as a whole, without distinguishing its ET and anion components.

To analyze how the change in the target space affects the
screened interactions, we denote the screening polarizations
of the 16orb and ET-target calculations by $P_{r,16}$ and
$P_{r,\ET}$, respectively, and define their difference as
\begin{equation}
P_A=P_{r,\ET}-P_{r,16}.
\end{equation}
Since the bare Coulomb interaction $v$ is common to both
calculations, the cRPA relation $W^{-1}=v^{-1}-P_r$ gives
\begin{equation}
W_{16}^{-1}-W_{\ET}^{-1}=P_A.
\end{equation}
Rearranging this relation, we obtain
\begin{equation}
W_{\ET}=[1-W_{16}P_A]^{-1}W_{16}.
\label{eq:PA}
\end{equation}
This expression allows us to interpret $W_{\ET}$ as the
interaction obtained by incorporating the additional
polarization $P_A$ into the already screened interaction
$W_{16}$, rather than starting from the bare interaction $v$.
The additional polarization includes anion-related
contributions and, in the weighted scheme, residual
polarization arising from ET--ET transitions
(Appendix~\ref{app:exclusion}).
The above relations are exact for the full interaction operators.
When $P_A$ is extracted from the inverse of Wannier-projected
interaction matrices, it should instead be regarded as an
effective polarization.

\subsection{Computational details of cRPA}
\label{sec:crpa_settings}

We perform static cRPA calculations ($\omega=0$) with
an energy cutoff of 3\,Ry for the polarization matrix,
using 1000 bands for the Cl and Br salts and 600 bands
for the NCS and Cu$_2$(CN)$_3$ salts.
The $k$ and $q$ meshes are identical to the $k$ mesh used
in the DFT calculations.
The Brillouin-zone integration is performed using the
tetrahedron method with a numerical broadening of
$\delta=0.1$\,eV.
The intraband (Drude) contribution at $\bm{q}=0$ is omitted,
while same-band transitions at finite $\bm{q}$ are treated
with the corresponding exclusion weights.
The direct exchange integrals $J_{ij}$ are calculated using
the same screened interaction.
The cutoff dependence, examined for the 16orb model of
\kET{Cu[N(CN)$_2$]Cl} ($d_8$, 15\,K), and further computational
details are given in Appendix~\ref{app:ecut}.
 The momentum meshes are kept fixed in the cRPA calculations;
the dependence on the broadening is examined in
Sec.~\ref{sec:channels} and Appendix~\ref{app:toy}.

\section{Dimer and monomer model parameters}
\label{sec:resultsA}

\squeezetable
\begin{table*}[t]
\caption{Hopping parameters (meV) and screened Coulomb interactions (eV) of the dimer models for the ten crystal structures. The bonds $a$ and $b$ connect the two dimer sublattices and each correspond to one $p$ and one $q$ molecular bond of Fig.~\ref{fig:structure}(a); $t_b$ differs from $t_a$ only in the $P2_1$ structure of the NCS salt. The bond $c$ runs along $b_2$ within a sublattice, and $d$ is the bond with the next-largest hopping within the same sublattice. The hopping parameters $t_a$, $t_b$, and $t_c$ are given as absolute values, while $t_d$ retains its sign. For the NCS salt, $W_a$ is averaged over the two inequivalent bonds $a$ and $b$. (S) and (G) denote the Schlueter and Geiser structures, respectively (Table~\ref{tab:structures}).}
\label{tab:dimer}
\begin{ruledtabular}
\begin{tabular}{ldddddddd}
\multicolumn{1}{c}{structure} & \multicolumn{1}{c}{$t_a$} & \multicolumn{1}{c}{$t_b$} & \multicolumn{1}{c}{$t_c$} & \multicolumn{1}{c}{$t_d$} & \multicolumn{1}{c}{$U$} & \multicolumn{1}{c}{$W_a$} & \multicolumn{1}{c}{$W_c$} & \multicolumn{1}{c}{$U/8t_a$} \\
\hline
NCS 15 K & 69.3 & 64.4 & 44.2 & -11.1 & 0.888 & 0.406 & 0.381 & 1.60 \\
Cu$_2$(CN)$_3$ (S) 5 K & 51.5 & \multicolumn{1}{c}{$=t_a$} & 50.8 & -6.9 & 0.906 & 0.384 & 0.381 & 2.20 \\
Cu$_2$(CN)$_3$ (S) 100 K & 52.0 & \multicolumn{1}{c}{$=t_a$} & 49.4 & -7.0 & 0.910 & 0.387 & 0.383 & 2.19 \\
Cu$_2$(CN)$_3$ (S) 300 K & 52.2 & \multicolumn{1}{c}{$=t_a$} & 46.7 & -5.5 & 0.930 & 0.399 & 0.404 & 2.23 \\
Cu$_2$(CN)$_3$ (G) 300 K & 54.3 & \multicolumn{1}{c}{$=t_a$} & 44.7 & -6.6 & 0.924 & 0.404 & 0.403 & 2.13 \\
Cl $d_8$ 15 K & 70.1 & \multicolumn{1}{c}{$=t_a$} & 37.1 & -8.1 & 0.812 & 0.375 & 0.348 & 1.45 \\
Cl $d_8$ 127 K & 69.3 & \multicolumn{1}{c}{$=t_a$} & 36.4 & -7.8 & 0.824 & 0.379 & 0.350 & 1.49 \\
Cl $h_8$ 15 K & 70.1 & \multicolumn{1}{c}{$=t_a$} & 37.0 & -8.1 & 0.809 & 0.374 & 0.347 & 1.44 \\
Br $d_8$ 20 K & 69.4 & \multicolumn{1}{c}{$=t_a$} & 38.0 & -9.6 & 0.785 & 0.367 & 0.340 & 1.41 \\
Br $d_8$ 127 K & 68.2 & \multicolumn{1}{c}{$=t_a$} & 36.8 & -8.8 & 0.816 & 0.380 & 0.352 & 1.49 \\
\end{tabular}
\end{ruledtabular}
\end{table*}

Table~\ref{tab:dimer} summarizes the dimer-model parameters
for the ten crystal structures.
The dominant hopping parameters agree with those obtained
in previous Wannier calculations to within approximately
1\,meV~\cite{Nakamura2009,Koretsune2014}
(Appendix~\ref{app:bands}).
The hopping ratio $t_c/t_a$ is closer to unity for the
Cu$_2$(CN)$_3$ salt than for the NCS, Cl, and Br salts,
indicating a more isotropic triangular lattice.
For Cu$_2$(CN)$_3$, the variation of this ratio among
structures measured at different temperatures is consistent
with previous studies~\cite{Jeschke2012,Koretsune2014}.

The screened dimer on-site interaction $U$ ranges from
0.785 to 0.930\,eV across the ten structures, whereas
the dimensionless interaction scale $U/8t_a$ ranges from
1.41 to 2.23, reflecting differences in both $U$ and $t_a$.
The nearest-neighbor Coulomb interaction is also substantial,
with $W_a/U=0.42$--$0.47$.
For the NCS and Cu$_2$(CN)$_3$ salts, the calculated $U$
values are 7--9\,\% larger than those reported in
Ref.~\cite{Nakamura2009} (Appendix~\ref{app:bands}).

\squeezetable
\begin{table*}[t]
\caption{Monomer-model parameters of the Cl and Br salts for the 16orb model and the ET-target model with weighted (w) or band-selection (bs) exclusion: on-site interaction $U_{\rm ET}$ (eV), hopping magnitudes $|t|$ (meV), screened interactions $W$ (eV), and direct exchange integrals $J$ (meV). The hopping parameters and bare Coulomb interactions are identical for all three settings; the hoppings are given only in the 16orb rows. The bond labels are defined in Fig.~\ref{fig:structure}(a).}
\label{tab:monomer}
\begin{ruledtabular}
\begin{tabular}{llddddddddddddd}
\multicolumn{1}{c}{structure} & \multicolumn{1}{c}{model} & \multicolumn{1}{c}{$U_{\rm ET}$} & \multicolumn{1}{c}{$t_{b_1}$} & \multicolumn{1}{c}{$t_p$} & \multicolumn{1}{c}{$t_{b_2}$} & \multicolumn{1}{c}{$t_q$} & \multicolumn{1}{c}{$W_{b_1}$} & \multicolumn{1}{c}{$W_p$} & \multicolumn{1}{c}{$W_{b_2}$} & \multicolumn{1}{c}{$W_q$} & \multicolumn{1}{c}{$J_{b_1}$} & \multicolumn{1}{c}{$J_p$} & \multicolumn{1}{c}{$J_{b_2}$} & \multicolumn{1}{c}{$J_q$} \\
\hline
Cl $d_8$ 15 K & 16orb & 1.638 & 208.7 & 101.0 & 67.7 & 42.7 & 0.805 & 0.616 & 0.566 & 0.563 & 4.82 & 2.69 & 1.59 & 3.28 \\
 & ET-target (w) & 1.276 &  &  &  &  & 0.556 & 0.465 & 0.420 & 0.431 & 4.67 & 2.64 & 1.56 & 3.21 \\
 & ET-target (bs) & 1.451 &  &  &  &  & 0.678 & 0.544 & 0.491 & 0.501 & 4.69 & 2.65 & 1.58 & 3.23 \\
Cl $d_8$ 127 K & 16orb & 1.679 & 206.8 & 98.8 & 66.6 & 42.2 & 0.818 & 0.630 & 0.576 & 0.573 & 4.42 & 2.46 & 1.49 & 3.04 \\
 & ET-target (w) & 1.314 &  &  &  &  & 0.573 & 0.485 & 0.436 & 0.447 & 4.30 & 2.42 & 1.47 & 2.98 \\
 & ET-target (bs) & 1.488 &  &  &  &  & 0.692 & 0.563 & 0.505 & 0.515 & 4.32 & 2.43 & 1.47 & 3.00 \\
Cl $h_8$ 15 K & 16orb & 1.616 & 207.1 & 101.1 & 67.1 & 42.8 & 0.801 & 0.614 & 0.564 & 0.561 & 4.93 & 2.84 & 1.60 & 3.41 \\
 & ET-target (w) & 1.258 &  &  &  &  & 0.560 & 0.463 & 0.418 & 0.429 & 4.76 & 2.78 & 1.57 & 3.33 \\
 & ET-target (bs) & 1.434 &  &  &  &  & 0.682 & 0.542 & 0.490 & 0.499 & 4.79 & 2.79 & 1.58 & 3.35 \\
Br $d_8$ 20 K & 16orb & 1.642 & 196.0 & 104.7 & 64.6 & 38.6 & 0.796 & 0.616 & 0.557 & 0.562 & 4.23 & 2.64 & 1.44 & 3.04 \\
 & ET-target (w) & 1.283 &  &  &  &  & 0.558 & 0.465 & 0.418 & 0.432 & 4.11 & 2.59 & 1.41 & 2.97 \\
 & ET-target (bs) & 1.455 &  &  &  &  & 0.675 & 0.542 & 0.485 & 0.499 & 4.13 & 2.60 & 1.42 & 2.99 \\
Br $d_8$ 127 K & 16orb & 1.665 & 194.7 & 99.9 & 62.8 & 40.4 & 0.812 & 0.623 & 0.567 & 0.570 & 4.39 & 2.78 & 1.38 & 3.04 \\
 & ET-target (w) & 1.313 &  &  &  &  & 0.585 & 0.479 & 0.432 & 0.445 & 4.27 & 2.73 & 1.35 & 2.98 \\
 & ET-target (bs) & 1.486 &  &  &  &  & 0.701 & 0.553 & 0.499 & 0.510 & 4.30 & 2.74 & 1.36 & 3.00 \\
\end{tabular}
\end{ruledtabular}
\end{table*}

\squeezetable
\begin{table*}[t]
\caption{Four-orbital monomer models of the NCS and Cu$_2$(CN)$_3$ salts (polymeric anion layers, no 16-orbital model): $U_{\rm ET}$ (eV), hopping magnitude $|t|$ (meV), and screened interaction $W$ (eV) on the bonds $b_1$, $p$, $b_2$, $q$ (the $P2_1$ structure of the NCS salt has two inequivalent $p$ and $q$ bonds, $p'$ and $q'$), the intra-dimer direct exchange $J_{b_1}$ (meV), and $U_{\rm ET}/8t_{b_1}$ (column $U/8t_{b_1}$). Bond assignment follows Ref.~\cite{Koretsune2014}. Static cRPA with weighted exclusion at $E^{\varepsilon}_{\rm cut}=3$~Ry. The NCS salt has two inequivalent ET molecules; its $U_{\rm ET}$ is their mean (1.621 and 1.698~eV).}
\label{tab:monomer4}
\begin{ruledtabular}
\begin{tabular}{l d dd dd dd dd dd dd dd}
\multicolumn{1}{c}{structure} & \multicolumn{1}{c}{$U_{\rm ET}$} & \multicolumn{1}{c}{$t_{b_1}$} & \multicolumn{1}{c}{$W_{b_1}$} & \multicolumn{1}{c}{$t_p$} & \multicolumn{1}{c}{$W_p$} & \multicolumn{1}{c}{$t_{p'}$} & \multicolumn{1}{c}{$W_{p'}$} & \multicolumn{1}{c}{$t_{b_2}$} & \multicolumn{1}{c}{$W_{b_2}$} & \multicolumn{1}{c}{$t_q$} & \multicolumn{1}{c}{$W_q$} & \multicolumn{1}{c}{$t_{q'}$} & \multicolumn{1}{c}{$W_{q'}$} & \multicolumn{1}{c}{$J_{b_1}$} & \multicolumn{1}{c}{$U/8t_{b_1}$} \\
\hline
NCS 15 K & 1.659 & 200.2 & 0.765 & 104.0 & 0.610 & 114.2 & 0.588 & 72.7 & 0.534 & 38.9 & 0.538 & 14.9 & 0.513 & 3.62 & 1.04 \\
Cu$_2$(CN)$_3$ (S) 5 K & 1.491 & 199.8 & 0.767 & 85.1 & 0.532 & \multicolumn{1}{c}{--} & \multicolumn{1}{c}{--} & 91.2 & 0.491 & 17.3 & 0.495 & \multicolumn{1}{c}{--} & \multicolumn{1}{c}{--} & 3.02 & 0.93 \\
Cu$_2$(CN)$_3$ (S) 100 K & 1.500 & 197.0 & 0.771 & 85.3 & 0.535 & \multicolumn{1}{c}{--} & \multicolumn{1}{c}{--} & 88.5 & 0.491 & 18.1 & 0.497 & \multicolumn{1}{c}{--} & \multicolumn{1}{c}{--} & 3.01 & 0.95 \\
Cu$_2$(CN)$_3$ (S) 300 K & 1.516 & 189.6 & 0.796 & 77.7 & 0.545 & \multicolumn{1}{c}{--} & \multicolumn{1}{c}{--} & 87.7 & 0.503 & 25.1 & 0.500 & \multicolumn{1}{c}{--} & \multicolumn{1}{c}{--} & 2.76 & 1.00 \\
Cu$_2$(CN)$_3$ (G) 300 K & 1.644 & 180.4 & 0.819 & 83.2 & 0.586 & \multicolumn{1}{c}{--} & \multicolumn{1}{c}{--} & 81.4 & 0.536 & 24.3 & 0.521 & \multicolumn{1}{c}{--} & \multicolumn{1}{c}{--} & 2.99 & 1.14 \\
\end{tabular}
\end{ruledtabular}
\end{table*}

Tables~\ref{tab:monomer} and \ref{tab:monomer4}
summarize the monomer-model parameters obtained using
the 16-orbital Wannier bases for the Cl and Br salts
and the four-orbital bases for the NCS and Cu$_2$(CN)$_3$ salts.
The intra-dimer hopping magnitude $|t_{b_1}|$ ranges from
180 to 209\,meV, and the intermolecular hoppings agree
with previous results~\cite{Koretsune2014}.
The screened monomer on-site interactions $U_{\ET}$
obtained for the NCS and Cu$_2$(CN)$_3$ salts
(1.49--1.66\,eV) are comparable to those of the
16orb models for the Cl and Br salts (1.62--1.68\,eV)
and larger than those obtained with weighted ET-target
exclusion for the latter salts.
Since these values are obtained for different compounds
and Wannier representations, their differences cannot
be attributed solely to anion-related screening (Appendix~\ref{app:bands}).

\section{Bond dependence and exclusion-scheme dependence of screening}
\label{sec:resultsB}

\subsection{Comparison of the two exclusion schemes}
\label{sec:ratios}

\begin{figure}
\includegraphics[width=\columnwidth]{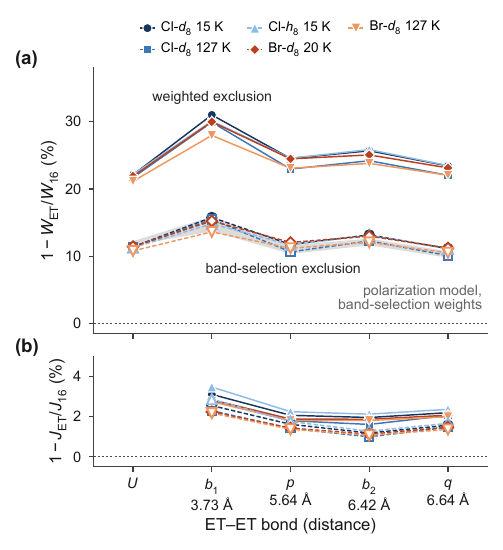}
\caption{\label{fig:ratio}
(a) Fractional reductions $1-W_{\ET}/W_{16}$ of the on-site
and intermolecular Coulomb interactions for the five Cl and
Br structures.
Filled and open symbols denote weighted and band-selection
exclusion, respectively.
The gray band indicates the range obtained from the Wannier
polarization model with band-selection weights
(Sec.~\ref{sec:channels}).
Bond distances correspond to the Cl-$d_8$ structure at 15\,K.
(b) Corresponding fractional reductions $1-J_{\ET}/J_{16}$
of the direct exchange integrals.
}
\end{figure}

Figure~\ref{fig:ratio} shows the fractional reductions in
the interactions upon changing the cRPA target space from
16 orbitals to the eight ET orbitals.
The two exclusion schemes yield a similar bond dependence
but substantially different magnitudes.
The on-site interaction $U_{\ET}$ decreases by
10.8--11.4\,\% with band selection and 21.1--22.2\,\%
with weighted exclusion.
The fractional reduction of the intra-dimer interaction
$W_{b_1}$ is 1.3--1.4 times that of $U_{\ET}$,
whereas those of the inter-dimer interactions are
approximately 0.9--1.2 times that of $U_{\ET}$.
The fractional reductions vary little among the five
structures examined.
Under the computational conditions employed
($5\times3\times5$ mesh, $\delta=0.1$\,eV),
weighted exclusion yields fractional reductions
approximately twice those obtained with band selection
(a factor of 1.9--2.2 for $U_{\ET}$ and the four
intermolecular interactions).
The origin of this difference is analyzed in Sec.~\ref{sec:channels}.

\subsection{Spatial dependence of screening and dielectric response}
\label{sec:distance}

\begin{figure*}
\includegraphics[width=\textwidth]{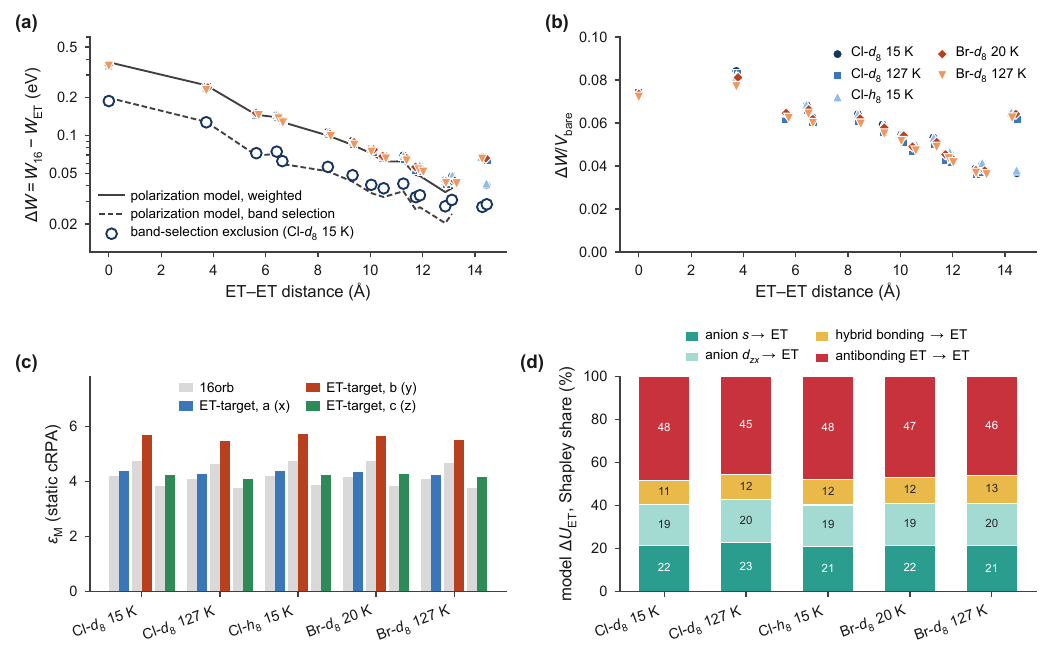}
\caption{\label{fig:mechanism}
(a) Additional screening $\Delta W=W_{16}-W_{\ET}$
as a function of the ET--ET distance for the five
structures with weighted exclusion.
Results from the Wannier polarization model and the
band-selection cRPA calculation are also shown for
Cl-$d_8$ at 15\,K.
(b) Additional screening normalized by the bare
Coulomb interaction, $\Delta W/V_{\mathrm{bare}}$.
(c) Static macroscopic dielectric constant
$\varepsilon_{\rm M}$ without the Drude contribution
for the 16orb and weighted ET-target calculations.
(d) Contributions of individual polarization channels
to $\Delta U_{\ET}$ in the Wannier polarization model,
evaluated using Shapley values (Sec.~\ref{sec:channels}).
}
\end{figure*}

The additional screening $\Delta W=W_{16}-W_{\ET}$
extends beyond the nearest-neighbor bonds and generally
decreases with increasing intermolecular distance
[Fig.~\ref{fig:mechanism}(a,b)].
For Cl-$d_8$ at 15\,K, $\Delta W$ obtained with weighted
exclusion decreases from 0.36\,eV on site to 0.04--0.05\,eV
at approximately 13\,\AA.
The normalized reduction $\Delta W/V_{\mathrm{bare}}$
is relatively large for the intra-dimer interaction
and for interlayer pairs separated by an anion layer,
indicating that the additional screening depends on
the spatial arrangement of the molecules as well as
their separation.

The increase in the macroscopic dielectric constant
upon changing the target space is largest along the
stacking direction [Fig.~\ref{fig:mechanism}(c)],
consistent with charge-transfer polarization between
the ET and anion layers
(Appendix~\ref{app:exclusion}).
Despite the substantially different on-site interactions,
the two exclusion schemes yield nearly identical
macroscopic dielectric constants (without the Drude
contribution), differing by at most
0.07 for each direction and structure
(band-selection results not shown).
 Similar macroscopic dielectric responses thus do not
necessarily imply similar effective local interactions.
The nonlocal-pseudopotential contribution to the
long-wavelength dielectric matrix is omitted
(Appendix~\ref{app:ecut}).

\subsection{Analysis of polarization channels}
\label{sec:channels}

To examine the microscopic origin of the additional screening,
we construct a density--density polarization model based on
the 16-orbital Wannier Hamiltonian.
By using $W_{16}$ as the reference interaction, we focus on
polarization processes within the 16-orbital space while
retaining the screening already incorporated in $W_{16}$.
This formulation allows us to examine individual polarization
channels and their combinations without repeating the full
cRPA calculations.

The polarization associated with channel $c$ is given by
\begin{multline}
P^{(c)}_{ab}(\bm q)
=
\frac{2}{N_k}
\sum_{\bm k}\sum_{n,m}
w^{(c)}_{nm}\,g_{nm}(\bm k,\bm q)\\
\times
A^{n\bm k\,*}_{a}A^{m\bm k+\bm q}_{a}
A^{n\bm k}_{b}A^{m\bm k+\bm q\,*}_{b}.
\label{eq:Ptoy}
\end{multline}
Here $a$ and $b$ label the Wannier orbitals, $n$ and $m$
label the bands, and $A^{n\bm k}_a$ denotes the orbital
component of the Wannier Hamiltonian eigenvector.
$N_k$ is the number of $\bm k$ points.
The static transition kernel is given by
\begin{equation}
g_{nm}(\bm k,\bm q)=
\frac{
(f_{n\bm k}-f_{m\bm k+\bm q})
(\epsilon_{n\bm k}-\epsilon_{m\bm k+\bm q})
}{
(\epsilon_{n\bm k}-\epsilon_{m\bm k+\bm q})^2+\delta^2
},
\label{eq:gnm}
\end{equation}
where $\epsilon$ and $f$ denote the band energies and
step-function occupations, respectively.
We use the same numerical broadening as in the RESPACK
calculations ($\delta=0.1$\,eV).

Within the 16-orbital Wannier model, the projection weight
onto the full model space is unity.
For weighted exclusion, the transition weight for the
additional polarization is therefore given by
$w^{(c)}_{nm}=(1-p_{n\bm k}p_{m\bm k+\bm q})\chi_c$,
where $\chi_c$ specifies the channel assignment.
This approximation neglects the residual polarization
within the 16-band manifold of the reference cRPA calculation.
We distinguish four channels according to the character
of the occupied states: anion $s$, anion $d_{zx}$,
bonding ET, and antibonding ET.
The channel classification, band-selection weights,
and numerical integration are described in
Appendix~\ref{app:toy}.

Within this model, the additional polarization is
approximated by the sum of individual channel contributions,
$P_A\simeq\sum_c P^{(c)}$.
 We evaluate
the screened interaction through Eq.~(\ref{eq:PA}).
To first order in the polarization, the interaction
reduction associated with channel $c$ is given by
\begin{equation}
\Delta W^{(c)}
\simeq -W_{16}P^{(c)}W_{16},
\label{eq:dW1}
\end{equation}
where the matrix products are evaluated at each $\bm q$.
At this order, the interaction reductions are additive
over the channels.
Higher-order terms, however, contain products of
polarizations from different channels, making the
interaction reductions nonadditive.
To account for this nonlinearity, we use Shapley
values~\cite{Shapley1953}, one of several possible
attribution rules, which assign contributions
to individual channels by averaging their marginal
contributions over all possible channel orderings.

\squeezetable
\begin{table*}[t]
\caption{Fractional reductions $1-W_{\ET}/W_{16}$ (\%) obtained from RESPACK with weighted (w) and band-selection (bs) exclusion and from the Wannier polarization model with band-selection weights (WP). The last four columns give the Shapley contributions (\%) to the model $\Delta U_{\ET}$ for weighted exclusion (Sec.~\ref{sec:channels} and Appendix~\ref{app:toy}).}
\label{tab:channels}
\begin{ruledtabular}
\begin{tabular}{l ddddd ddddd ddddd dddd}
\multicolumn{1}{c}{structure} & \multicolumn{1}{c}{$U$(w)} & \multicolumn{1}{c}{$b_1$} & \multicolumn{1}{c}{$p$} & \multicolumn{1}{c}{$b_2$} & \multicolumn{1}{c}{$q$} & \multicolumn{1}{c}{$U$(bs)} & \multicolumn{1}{c}{$b_1$} & \multicolumn{1}{c}{$p$} & \multicolumn{1}{c}{$b_2$} & \multicolumn{1}{c}{$q$} & \multicolumn{1}{c}{$U$(WP)} & \multicolumn{1}{c}{$b_1$} & \multicolumn{1}{c}{$p$} & \multicolumn{1}{c}{$b_2$} & \multicolumn{1}{c}{$q$} & \multicolumn{1}{c}{$s$} & \multicolumn{1}{c}{$d_{zx}$} & \multicolumn{1}{c}{hyb} & \multicolumn{1}{c}{anti} \\
\hline
Cl $d_8$ 15 K & 22.1 & 31.0 & 24.5 & 25.7 & 23.4 & 11.4 & 15.8 & 11.8 & 13.2 & 11.1 & 12.1 & 15.9 & 11.3 & 12.6 & 10.6 & 22 & 19 & 11 & 48 \\
Cl $d_8$ 127 K & 21.7 & 29.9 & 23.0 & 24.2 & 22.0 & 11.4 & 15.5 & 10.7 & 12.3 & 10.1 & 12.3 & 15.7 & 10.4 & 11.9 & 9.8 & 23 & 20 & 12 & 45 \\
Cl $h_8$ 15 K & 22.2 & 30.1 & 24.6 & 25.9 & 23.5 & 11.3 & 14.8 & 11.7 & 13.1 & 11.1 & 11.9 & 14.8 & 11.2 & 12.5 & 10.5 & 21 & 19 & 12 & 48 \\
Br $d_8$ 20 K & 21.9 & 30.0 & 24.5 & 25.1 & 23.1 & 11.4 & 15.2 & 12.1 & 13.0 & 11.2 & 12.2 & 15.4 & 11.6 & 12.5 & 10.7 & 22 & 19 & 12 & 47 \\
Br $d_8$ 127 K & 21.2 & 28.0 & 23.1 & 23.8 & 22.0 & 10.8 & 13.6 & 11.2 & 12.1 & 10.5 & 11.6 & 13.7 & 10.8 & 11.6 & 10.0 & 21 & 20 & 13 & 46 \\
\end{tabular}
\end{ruledtabular}
\end{table*}

The model reproduces the fractional reductions obtained
from RESPACK for the ET interactions in both exclusion
schemes within 1.2 percentage points and the difference
in $\Delta U_{\ET}$ between the two prescriptions
within 3\,\%
(Table~\ref{tab:channels} and Appendix~\ref{app:toy}).
Since the model uses $W_{16}$ and the underlying electronic
structure obtained from the first-principles calculations,
it provides an interpretation of the cRPA results rather
than an independent validation.

Figure~\ref{fig:mechanism}(d) shows the Shapley contributions
to $\Delta U_{\ET}$ for weighted exclusion.
The antibonding ET channel gives the largest contribution
(45--48\,\%), followed by the anion $s$, anion $d_{zx}$,
and bonding ET channels.
A separate Shapley analysis of the difference between
the two exclusion prescriptions assigns 84--89\,\% of
the model difference in $\Delta U_{\ET}$ between the two
prescriptions to the antibonding ET channel.
A decomposition based on the Dyson equation yields
similar results (Appendix~\ref{app:toy}).

Although the antibonding ET bands (the upper four of the eight
selected bands at each $\bm k$) have an anion weight $1-p$ of
only 4--5\,\% on average over the $5\times3\times5$ mesh (their average weight outside the 16-orbital subspace is below 0.02\,\%), their low-energy
polarization contributes to screening through the
residual weights in the weighted prescription.
The polarization-channel analysis thus suggests that
residual target-band self-screening is the dominant
contribution to the difference between the two prescriptions.

Because the two prescriptions also differ in their treatment
of anion-related transitions, we performed an additional cRPA
calculation for Cl-$d_8$ at 15\,K that excludes ET--ET transitions
as in weighted exclusion but retains all anion-related transitions:
residual ET--ET self-screening accounts for essentially the whole
difference, and the treatment of the anion-related transitions
changes it by less than 10\,\% in the opposite direction.
Within the Wannier polarization model, reducing the
numerical broadening $\delta$ increases the difference
in screening between the two prescriptions, whereas
the band-selection result changes much less; a full cRPA
calculation for Cl-$d_8$ at 15\,K confirms this behavior
(Appendix~\ref{app:toy}).

\subsection{Direct exchange interactions}
\label{sec:exchange}

At the polarization cutoff employed (3\,Ry), the direct
exchange integrals $J$ exhibit much smaller fractional
reductions than the density--density interactions
[Fig.~\ref{fig:ratio}(b)].
For both exclusion schemes, the reduction in $J$ is less
than 3.5\,\%, and the values obtained with the two
prescriptions differ by less than 1\,\%.

Unlike the orbital density $|\phi_i(\bm r)|^2$,
the exchange density $\phi_i^*(\bm r)\phi_j(\bm r)$
has no monopole moment for $i\neq j$ because of the
orthogonality of the Wannier orbitals.
Its reduced coupling to long-wavelength polarization
may partly account for the smaller changes in $J$.
The direct exchange integrals are more sensitive to
the polarization cutoff than the density--density
interactions.
For the 16orb model of Cl-$d_8$ at 15\,K, $J$ decreases
by 7--9\,\% when the cutoff is increased from 3 to 6\,Ry
(Appendix~\ref{app:ecut}).
For Cl-$d_8$ at 15\,K, the fractional reductions are
nearly unchanged when the cutoff is increased from 3 to
6\,Ry (by less than 1 percentage point in either scheme).

\section{Monomer-to-dimer mapping in the molecular-orbital limit}
\label{sec:resultsC}

\begin{figure*}
\includegraphics[width=\textwidth]{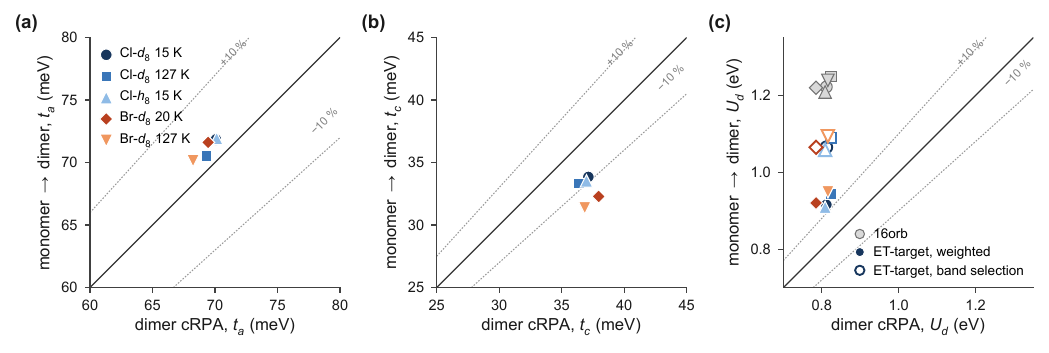}
\caption{\label{fig:mo}
Comparison of dimer-model parameters estimated from
the monomer model using Eq.~(\ref{eq:map}) with those
obtained directly from the dimer Wannier functions
for the five Cl and Br structures.
(a) $|t_a|$ and (b) $|t_c|$ from the ET block of
the 16-orbital Hamiltonian.
(c) On-site interaction $U_d$ estimated using the
16orb (gray) and ET-target interactions with weighted (filled)
and band-selection (open) exclusion.
The solid and dotted lines indicate equality and
deviations of $\pm10$\,\%, respectively.
}
\end{figure*}

We examine the relation between the monomer and dimer
model parameters using a molecular-orbital approximation.
By approximating the dimer Wannier orbital as an
antibonding combination of two ET molecular orbitals,
the dimer-model parameters are estimated as
\begin{equation}
|t_a| \simeq \tfrac12(|t_p|+|t_q|),\quad
|t_c| \simeq \tfrac12|t_{b_2}|,\quad
U_d \simeq \tfrac12(U_{\ET}+W_{b_1}).
\label{eq:map}
\end{equation}
The estimate of $U_d$ neglects direct exchange and
bond-charge matrix elements (Appendix~\ref{app:mo}).
Here $U_d$ denotes the Coulomb matrix element of the
antibonding orbital, rather than the effective repulsion
defined from the many-body energies of an isolated
dimer~\cite{ScrivenPowell2009PRB}.

Figure~\ref{fig:mo} compares these estimates with the
parameters obtained directly from the dimer Wannier
functions.
The deviations are 1--2\,meV for $|t_a|$ and 3--6\,meV
for $|t_c|$.
For Br-$d_8$ at 127\,K, an explicit Wannier basis
transformation that includes contributions from orbitals
beyond the two ET molecules reduces the deviations in
both hoppings to less than 0.1\,meV
(Appendix~\ref{app:mo}).

Larger deviations are found for the screened Coulomb
interactions.
The molecular-orbital estimate of $U_d$ systematically
exceeds the directly calculated dimer interaction for
all three screening settings.
For Br-$d_8$ at 127\,K, accounting for the spatial
extent of the dimer Wannier function reduces the
mapped interaction by approximately 10\,\%.
Other contributions may arise from the omitted
interaction matrix elements, particularly bond-charge
terms, and from differences in the excluded
polarization (Appendix~\ref{app:mo}).
Unlike the hopping parameters, the screened interactions
depend on both the Wannier basis and the cRPA target
space.
A basis transformation alone is therefore insufficient
for a quantitative comparison of the screened monomer
and dimer interactions.

\section{Discussion}
\label{sec:discussion}

\emph{Implications for molecular conductors.}
Residual target-band screening in weighted cRPA has
previously been discussed in transition metals and
their compounds~\cite{Amadon2014,Kaltak2025spectral,Reddy2025,Carta2026}.
 In the Cl and Br salts, residual polarization among the
antibonding ET bands, which are only weakly hybridized with
the anion states, accounts for most of the difference between
the two prescriptions (Sec.~\ref{sec:channels}).
Similar sensitivity to the exclusion prescription
may arise in other molecular conductors with weak
hybridization between conducting and counter-ion
or acceptor states.
The additional screening examined here is distinct
from the screening by neighboring conducting layers
considered in dimensional downfolding~\cite{Shinaoka2012}.
Since our target space includes the ET bands of all
conducting layers, additional interlayer screening
would need to be considered when constructing a
single-layer effective model.

\emph{Choice of effective model and exclusion scheme.}
For the Cl and Br salts, the ET block of the
16-orbital Wannier Hamiltonian provides a practical
choice for the in-plane one-electron part of monomer models
(Appendix~\ref{app:lowdin}).
The corresponding ET-target on-site interactions
are $U_{\ET}=1.43$--$1.49$\,eV with band selection
and $1.26$--$1.31$\,eV with weighted exclusion
under the computational conditions employed.
The anion-mediated correction to the interlayer hopping
found by L\"owdin partitioning may be relevant when
constructing effective models for the three-dimensional
electronic structure.
Band selection avoids the residual screening between the
selected ET bands and therefore provides a useful reference
for assessing its effect.
However, the excluded Bloch-band subspace does not necessarily
coincide with the ET Wannier subspace, and neither prescription
provides a rigorous bound on a unique physical interaction.

For dimer models, the parameters in
Table~\ref{tab:dimer} allow direct comparison
with previous studies~\cite{Nakamura2009,Koretsune2014}.
 Since the dimer target bands of the Cl and Br salts are
also entangled with anion bands, residual target-band
screening may contribute to their smaller dimer $U$ values,
although its magnitude has not been quantified.
Given the substantial interdimer interaction (Sec.~\ref{sec:resultsA}), $(U-W_a)/8|t_a|$ provides an additional interaction scale alongside $U/8|t_a|$~\cite{Kanno2021}.
Using the molecular-orbital estimates, the two ET-target prescriptions yield differences of approximately 0.16 in $(U_d-W_a)/8|t_a|$ and 0.25--0.26 in $U_d/8|t_a|$ (Appendix~\ref{app:mo}).
These differences illustrate the possible impact of the exclusion prescription on the estimated interaction scales, rather than quantify the uncertainty of the directly calculated dimer interactions.
The implications for the electronic phases and effective spin interactions remain to be examined using many-body calculations.

\emph{Limitations and outlook.}
 The weighted-exclusion screening is sensitive to numerical broadening (Sec.~\ref{sec:channels}); the momentum-sampling dependence of the full cRPA results and the cutoff dependence of $J$ require further tests.
The present calculations are restricted to static screening. 
Given the proximity of the anion bands to the Fermi energy, the frequency dependence of the effective interactions may also be relevant.
Furthermore, the model calculations in Appendix~\ref{app:toy} indicate that both the magnitude and bond dependence of screening can be sensitive to the relative positions of the anion and ET bands.

The separation of target and screening polarization within cRPA also has limitations arising from correlations between the target and other electronic degrees of freedom~\cite{Honerkamp2018,Kinza2015,Shinaoka2015}.
Treating the anion orbitals explicitly in an extended effective Hamiltonian provides an alternative to integrating out their polarization.
The present bond-resolved analysis is restricted to the Cl and Br salts.
Extending the analysis to the NCS and Cu$_2$(CN)$_3$ salts would require suitable Wannier representations including their anion-derived states.

\section{Conclusions}
\label{sec:conclusions}

We investigated the additional screening in the Cl
and Br salts of \kET{$X$} by varying the cRPA target
space within a fixed 16-orbital Wannier basis and
comparing weighted and band-selection exclusion.
Both prescriptions yield a similar bond dependence
of the fractional reductions in the Coulomb interactions,
but substantially different screening magnitudes.
Under the computational conditions employed, the
ET on-site interaction decreases by approximately
11\,\% with band selection and 21--22\,\% with weighted
exclusion, whereas the direct exchange integrals
change by only a few percent.
Despite these differences in the local interactions,
the macroscopic dielectric constants, evaluated without
the Drude contribution, are nearly identical for the
two prescriptions.

The Wannier polarization model indicates that residual
self-screening among the antibonding ET bands accounts
for most of the difference between the two prescriptions,
although their average anion character is only
4--5\,\%.
This contribution is sensitive
to numerical broadening, as confirmed by a full cRPA
calculation for one structure.
We also provide dimer and monomer model parameters
for ten crystal structures and examine the relation
between the two models in the molecular-orbital limit.
Our results highlight the importance of examining
the exclusion-scheme dependence of effective
interactions, even in molecular conductors with
weakly hybridized target bands.

\section*{Data availability}
The Wannier-basis model parameters of the ten structures (the RESPACK model files
\texttt{zvo\_*.dat}), the numerical data underlying the figures and tables, the analysis and
plotting scripts, and the source code of the locally modified RESPACK version (Appendix~\ref{app:ecut})
are available in the ISSP Data Repository at \url{https://isspns-gitlab.issp.u-tokyo.ac.jp/k-yoshimi/kappa-et-models}. The crystal structures are those of Ref.~\cite{Koretsune2014} and are not redistributed.

\begin{acknowledgments}
We thank Kota Ido, Takahiro Misawa, and Masatoshi Imada for fruitful discussions. The
calculations were performed using the facilities of the Supercomputer Center, the Institute for
Solid State Physics, the University of Tokyo. This work was supported by a Grant-in-Aid for
Scientific Research (Nos.\ JP26K00652 and JP23H04869) from the Ministry of
Education, Culture, Sports, Science and Technology, Japan. TK is also supported by JST-Mirai
Program (JPMJMI20A1), JST-ASPIRE (JPMJAP2317, JPMJAP2512), and the Center for Science and Innovation in
Spintronics (CSIS), Tohoku University.

\end{acknowledgments}

\section*{AI Use Disclosure}
The authors used generative AI tools in this work. Claude (Anthropic; Claude Fable 5.1 and Opus 5.5) was used to assist with the modifications to RESPACK (Appendix~\ref{app:ecut}), the development of the analysis and plotting scripts, including the Wannier polarization model of Sec.~\ref{sec:channels}, and manuscript editing.
ChatGPT (OpenAI; GPT-6.2) was used to assist with the review of mathematical expressions, scientific interpretation, and manuscript editing.
The authors directed the software development and analyses, reviewed the AI-assisted code, and verified the numerical results against the calculation outputs, including automated checks of the computed values reported in the text and tables against the outputs.
The authors take full responsibility for the scientific content of the manuscript.

\appendix

\section{One-electron Hamiltonian of the ET model}
\label{app:lowdin}

To examine the effect of neglecting hopping processes mediated by the anion orbitals in the ET block of the 16-orbital Wannier Hamiltonian, we compare this block with two eight-orbital Hamiltonians constructed by L\"owdin partitioning and band projection.
These tests concern only the one-electron Hamiltonian;
the screened interactions are obtained directly from
the cRPA calculations described in Sec.~\ref{sec:crpa}.

\emph{(A) L\"owdin partitioning.}
Eliminating the anion degrees of freedom from the
16-orbital Hamiltonian by L\"owdin partitioning~\cite{Lowdin1951,Lowdin1962}
yields the energy-dependent
effective Hamiltonian
\begin{equation}
H_{\rm eff}(E)
=
H_{\ET\ET}
+
H_{\ET A}(E-H_{AA})^{-1}H_{A\ET},
\label{eq:lowdin}
\end{equation}
where $\ET$ and $A$ denote the ET and anion orbital
subspaces, respectively.
The second term represents the correction to the
ET block due to hybridization with the anion orbitals.
We evaluate this Hamiltonian at $E=E_F$.

\emph{(B) Band projection.}
At each $\bm k$, we select the eight bands with the
largest ET weights and orthonormalize their projected
ET components by symmetric L\"owdin orthogonalization~\cite{Lowdin1950}.
The resulting Hamiltonian reproduces the eigenvalues
of the selected bands at the sampled $\bm k$ points.

\begin{figure*}
\includegraphics[width=\textwidth]{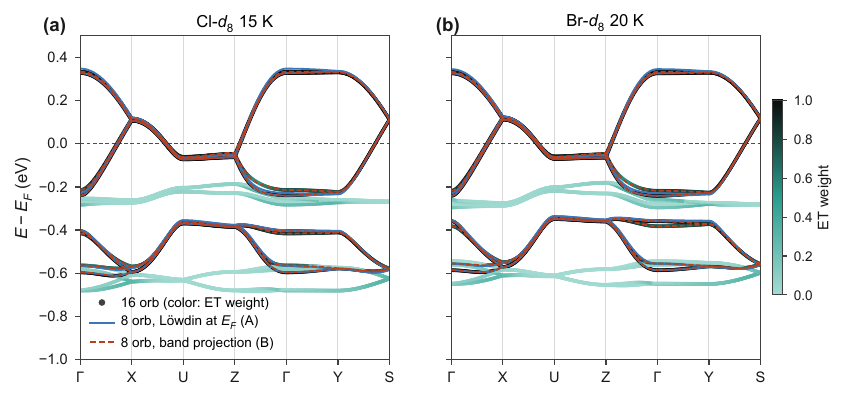}
\caption{\label{fig:lowdin}
Band dispersions of the 16-orbital Wannier Hamiltonian
(color scale: ET weight) and the eight-orbital
Hamiltonians obtained by L\"owdin partitioning at
$E=E_F$ (method A) and band projection (method B).
(a) Cl-$d_8$ at 15\,K and (b) Br-$d_8$ at 20\,K.
}
\end{figure*}

Figure~\ref{fig:lowdin} compares the band dispersions
obtained using these two methods with those of the
16-orbital Hamiltonian.
Relative to the original ET block, method A changes
the intralayer hopping parameters ($b_1$, $p$, $b_2$, $q$)
by at most 2\,meV and shifts the ET on-site level upward
by 5--7\,meV.
The antibonding bands are reproduced with a
root-mean-square deviation of 4--5.5\,meV on a $10\times6\times10$ mesh.
The hopping parameters obtained with method B differ
from those of method A by at most 2.0\,meV.

In contrast, the interlayer hopping through the anion layer
between ET molecules stacked along the $b$ axis
(14.2--14.5\,\AA\ apart) increases from 0.7--1.8 to
5.8--7.3\,meV (5.7--7.0\,meV with method B).
Accordingly, the average width of the $k_b$ dispersion of
the bands within 50\,meV of $E_F$ is 4.5--5.4\,meV for the
16-orbital Hamiltonian and 4.6--5.6\,meV for method A,
but only 0.5--1.4\,meV for the original ET block.
Because the anion bands lie only 0.17--0.19\,eV below $E_F$,
this interlayer correction depends on the energy at which it
is evaluated (4.5--5.8\,meV at $E_F+0.1$\,eV and
8.8--10.7\,meV at $E_F-0.1$\,eV).
These results indicate that the corrections to the
intralayer ET hopping parameters are small within
the present Wannier representation, whereas the
anion-mediated contribution to interlayer hopping
is appreciable.

For comparison, we also construct eight Wannier orbitals
directly from the ET HOMO bands of the Cl and Br salts.
The overlap between the ET and anion bands prevents
their separation by an energy window alone.
For Cl-$d_8$ at 15\,K, the off-diagonal contribution
to the Wannier spread, $\Omega_{\rm OD}$  (summed over the
Wannier functions), is 65\,bohr$^2$ for this construction, compared with
6.0\,bohr$^2$ for the 16-orbital basis and
3.7\,bohr$^2$ for the dimer basis.
The hopping magnitudes differ from those of the
16-orbital ET block by 6--8\,\% for $b_1$ and
31--36\,\% for $q$.
The corresponding cRPA on-site interactions
($U_{\ET}=1.20$--$1.25$\,eV) are close to those
obtained with weighted ET-target exclusion.
Since this construction also changes the Wannier basis,
the difference in the interactions cannot be attributed
solely to screening.
This directly constructed eight-orbital model is not
used in the subsequent analysis.

\section{Exclusion of the entangled target bands}
\label{app:exclusion}

\emph{Band selection.}
 The anion-derived bands that are not selected have an average ET weight of
6\,\%, reaching 32--38\,\%; conversely, the
anion weight of selected ET bands reaches
39--53\,\% near anticrossings.
We select the eight bands with the largest
ET weight at each $\bm k$, rather than using
a fixed threshold $p>1/2$.
The two criteria agree on the production mesh
for four of the five structures.
For Cl $d_8$ at 127~K, however, a selected band
has $p=0.47$ at four of the 75 $\bm k$ points.
 With the rank rule, the transition
weights $\chi_{n\bm k}\chi_{m\bm k+\bm q}$ used here coincide with those of s-cRPA, whose authors
argue that the rule implicitly accounts for the off-diagonal elements
of the target projector~\cite{Kaltak2025spectral}.
In the  Wannier polarization model,
replacing the rank rule by the threshold rule
changes $W_{16}/W_{\ET}$ by at most 1\,\% without broadening
and by at most 1.8\,\% with the production broadening
for this structure.

\emph{Effective polarization.}
Equation~(\ref{eq:PA}) defines the effective
additional polarization $P_A$ associated with
changing the target from 16 orbitals to ET orbitals.
The corresponding changes in transition-exclusion
weights are
$p_n^{(16)}p_m^{(16)}-\chi_n\chi_m$
for band selection and
$p_n^{(16)}p_m^{(16)}-p_np_m$
for weighted exclusion.
The band-selection difference contains
anion-to-ET charge-transfer transitions, minus
the small residual screening retained in the
16-orbital calculation. Weighted exclusion
additionally retains ET--ET transitions with
weights approximately $1-p_np_m$.
At $\bm q=0$, the effective polarization
matrices of the two schemes differ by less
than 6\,\% in each block. The positive
ET--anion blocks (ET--$s$: $0.054$;
ET--$d_{zx}$: $0.035$~eV$^{-1}$ per cell),
together with the approximately
charge-conserving sum $\sum P_A\simeq0$,
are consistent with interlayer
charge-transfer polarization.

\section{cRPA settings and cutoff dependence}
\label{app:ecut}

\emph{Computational details.}
RESPACK evaluates the polarization using the generalized
tetrahedron method with a broadening $\delta=0.1$\,eV
in the resonant and antiresonant denominators.
Occupations are step functions at the DFT Fermi energy.
The nonlocal-pseudopotential contribution
$[V_{\rm NL},\bm r]$ to the head and wings of the
long-wavelength dielectric matrix is omitted.
The direct exchange integrals $J$ were evaluated
only for lattice vectors with $R_3=0$  (an input setting).
Each bond value is averaged over the available
symmetry-equivalent pairs (at least half of the shell).

We use a locally modified version of RESPACK, archived
with checksums.
The modifications include MPI parallelization, faster
Fourier transforms, restart functions for
\texttt{calc\_w3d} and \texttt{calc\_j3d},
per-$\bm q$ timing, and numerical safeguards in the
tetrahedron integration of \texttt{calc\_chiqw}.
An out-of-range array access in the overlap matrix of
\texttt{calc\_wannier} was also removed.
These modifications and the analysis scripts were written
with the assistance of generative AI tools (see the AI Use Disclosure).

At $\omega=0$, only the real part of the broadened
transition kernel is kept.
A transition from an occupied to an empty state with
energy difference $\Delta>0$ then contributes
$-2\Delta/(\Delta^2+\delta^2)$ per spin, the sum of the
resonant and antiresonant terms (the two orderings of
$n$ and $m$ in Eq.~\eqref{eq:gnm}), which equals the
retarded static response at finite $\delta$;
in the tetrahedron integration this is the integrand,
with $\Delta$ interpolated linearly within each tetrahedron.
The discarded imaginary part, $-2\delta/(\Delta^2+\delta^2)$,
arises from the finite broadening and makes
$\chi_{\bm G\bm G'}(\bm q)$ non-Hermitian in the public version.
With the real kernel, $\chi_{\bm G\bm G'}(\bm q)$ is Hermitian
and negative semidefinite, and its complex off-diagonal
elements are retained.

\begin{figure}
\includegraphics[width=\columnwidth]{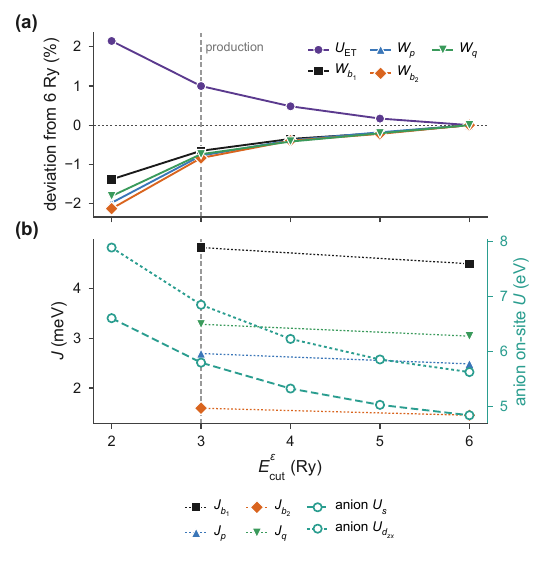}
\caption{\label{fig:ecut}
Polarization cutoff dependence of the cRPA interactions
for the 16orb model of
$\kappa$-(ET)$_2$Cu[N(CN)$_2$]Cl ($d_8$, 15\,K).
(a) Relative deviations of the ET density--density
interactions from their values at 6\,Ry.
(b) Direct exchange integrals and anion on-site
interactions $U_s$ and $U_{d_{zx}}$.
The dashed line indicates the cutoff used throughout
this work (3\,Ry).
}
\end{figure}

\emph{Cutoff dependence.}
Figure~\ref{fig:ecut} shows the dependence of the
interactions on the polarization energy cutoff
$E^\varepsilon_{\rm cut}$ for the 16orb model of
Cl-$d_8$ at 15\,K.
The results are obtained by truncating and inverting
the plane-wave sub-blocks of the dielectric matrix
calculated at 6\,Ry.
At 3\,Ry, this procedure reproduces the original
calculation to machine precision.
Increasing the cutoff from 3 to 6\,Ry changes
$U_{\ET}$ and the ET--ET density--density interactions
by approximately 1\,\% or less, whereas the direct
exchange integrals decrease by 7--9\,\%.
The anion on-site interactions decrease by 16--18\,\%,
from 5.8 to 4.8\,eV for the $s$ orbital and from
6.8 to 5.6\,eV for the $d_{zx}$ orbital, and their convergence has not been established at 6\,Ry.

\section{Wannier interpolation and comparison with previous studies}
\label{app:bands}

\begin{figure*}
\includegraphics[width=\textwidth]{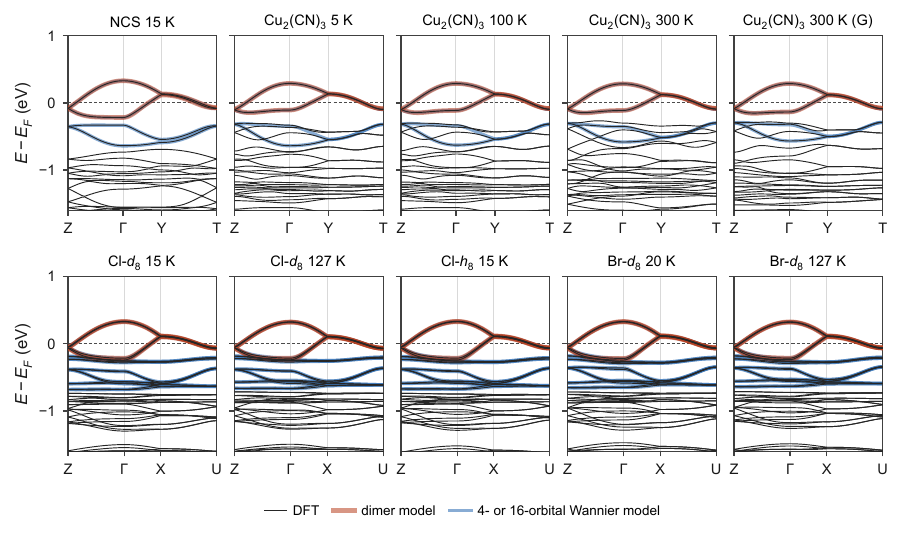}
\caption{\label{fig:bandfit}
DFT bands (black) and Wannier-interpolated bands
of the dimer model (red) and of the four-orbital monomer model
(NCS and Cu$_2$(CN)$_3$) or the 16-orbital model (Cl and Br) (blue)
for the ten crystal structures.
The high-symmetry points are given in reciprocal
lattice coordinates:
Z $=(0,0,\tfrac12)$, $\Gamma=(0,0,0)$,
X $=(\tfrac12,0,0)$, Y $=(0,\tfrac12,0)$,
U $=(\tfrac12,0,\tfrac12)$, and
T $=(0,\tfrac12,\tfrac12)$.
}
\end{figure*}

\begin{figure*}
\includegraphics[width=\textwidth]{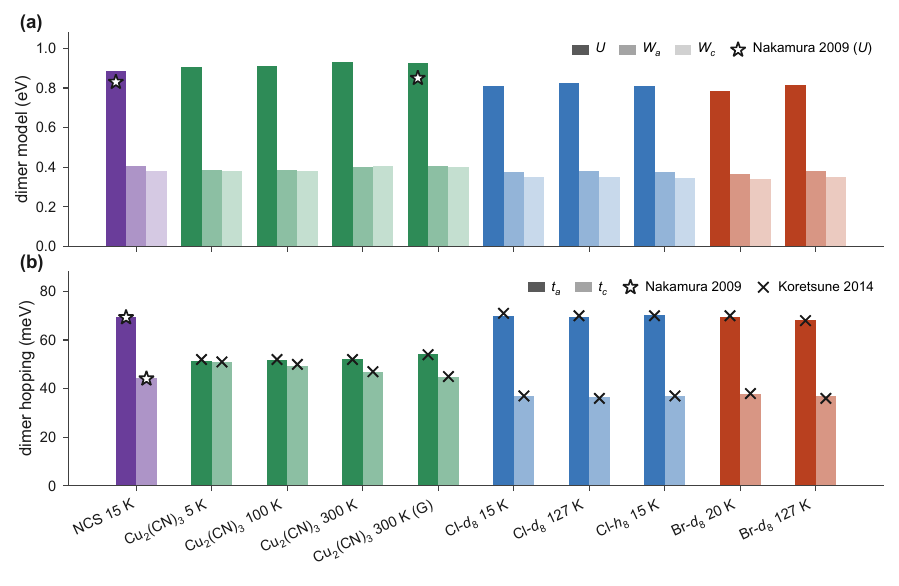}
\caption{\label{fig:dimer}
Dimer-model parameters for the ten crystal structures
(Table~\ref{tab:dimer}).
(a) On-site interaction $U$ and interdimer interactions
$W_a$ and $W_c$, with stars denoting the cRPA results
of Ref.~\cite{Nakamura2009}.
(b) Hopping parameters $t_a$ and $t_c$,
with stars denoting the Wannier results of Ref.~\cite{Nakamura2009}
and crosses those of Ref.~\cite{Koretsune2014}.
Colors distinguish the anion species.
}
\end{figure*}

Figure~\ref{fig:bandfit} compares the Wannier-interpolated
bands with the DFT bands for all ten structures.
Figure~\ref{fig:dimer} compares the dimer-model parameters
with previous cRPA and Wannier calculations.

\emph{Hopping anisotropy.}
For the Cu$_2$(CN)$_3$ salt, the values of $t_c/t_a$ reported by Jeschke
\emph{et al.}~\cite{Jeschke2012}
are 8--13\,\% smaller than ours.
Koretsune and Hotta~\cite{Koretsune2014} attributed
this difference to the dimer approximation
$t'=t_{b_2}/2$ used in Ref.~\cite{Jeschke2012}.
Differences between crystal samples may also contribute.

\emph{Comparison with previous cRPA interactions.}
Our dimer on-site interactions are 7\,\% and 9\,\%
larger than those reported by Nakamura
\emph{et al.}~\cite{Nakamura2009} for the NCS and
Cu$_2$(CN)$_3$ salts, respectively.
Although the crystal structures, $k$ meshes, and
target-band definitions are the same, the calculations
differ in several numerical settings, including
the polarization cutoff, the treatment of the
nonlocal-pseudopotential contribution, the number
of empty bands, numerical broadening, the wave-function
cutoff, and the pseudopotentials.
The individual effects of these differences have
not been quantified.

\emph{Structural dependence and band entanglement.}
For the Cl and Br salts, the dimer on-site interaction $U$
changes by 0.01--0.03\,eV between the low- and high-temperature
structures (by at most 0.03\,eV among the Cu$_2$(CN)$_3$ structures) and by less than 0.01\,eV between the
hydrogenated and deuterated Cl structures at 15\,K.

\emph{Comparison of monomer interactions.}
The bare on-site interactions differ by about 6\,\%
among the four-orbital models of the NCS and
Cu$_2$(CN)$_3$ salts and the 16orb models of the
Cl and Br salts.
The screened interactions may also depend on
differences in band entanglement, Wannier functions,
and the polarization channels included in screening.
For example, the four-orbital $U_{\ET}$ values
for the two Cu$_2$(CN)$_3$ structures measured
at 300\,K differ by approximately 8\,\%, despite
their similar dimer interactions.
These comparisons do not isolate the contribution
of any individual factor.

\section{Wannier polarization model}
\label{app:toy}

\emph{Model and implementation.}
The model described in Sec.~\ref{sec:channels} uses the
16-orbital Wannier Hamiltonian and the reference interaction
$W_{16}$ obtained from RESPACK.
The Fourier conventions are
$H(\bm k)=\sum_{\bm R}H(\bm R)e^{-i\bm k\cdot\bm R}$
and
$W(\bm q)=\sum_{\bm R}W(\bm R)e^{-i\bm q\cdot\bm R}$.

Transitions are classified according to the character of
the occupied states.
Anion-majority states are divided into the $s$ and
$d_{zx}$ channels according to their orbital weights,
while ET-majority states are assigned to the bonding
(hybrid) or antibonding channel, with the four highest
ET bands defining the latter.
 Transitions into anion-majority empty states are assigned
to the antibonding channel; their contribution vanishes
because no anion-majority state lies above $E_F$.
For weighted exclusion, the transition weight is
$(1-p_{n\bm k}p_{m\bm k+\bm q})\chi_c$;
for band selection, it is
$(1-\chi_{n\bm k}\chi_{m\bm k+\bm q})\chi_c$.

We use the same $5\times3\times5$ momentum mesh,
Fermi energy, and broadening $\delta=0.1$\,eV as in
the RESPACK calculations.
Same-band transitions are included at finite $\bm q$ and
excluded at $\bm q=0$, as in RESPACK.
Band energies are interpolated on a $6^3$ sub-grid
within each mesh cell, and the contributions are
distributed to its corners.
 For Cl-$d_8$ at 15\,K, increasing the sub-grid to $10^3$ changes the
interaction ratios by at most 0.3\,\%.
The $q$ mesh is kept fixed because Fourier interpolation
of the available $W_{16}(\bm q)$ does not preserve
positive definiteness.

\emph{Comparison with RESPACK.}
For the ET on-site interaction, the model yields
$W_{16}/W_{\ET}=1.286$--$1.300$ (weighted) and
$1.131$--$1.140$ (band selection), compared with
$1.268$--$1.285$ and $1.121$--$1.129$, respectively,
in RESPACK.
The difference in $\Delta U_{\ET}$ between the two
prescriptions is $0.176$--$0.180$\,eV in the model
and $0.172$--$0.176$\,eV in RESPACK.
The anion on-site interactions are less accurately
reproduced ($W_{16}/W_{\ET}=1.25$--$1.38$ in the
model and $1.08$--$1.12$ in RESPACK, for both orbitals
and both prescriptions).
We therefore restrict the channel analysis to
ET-related interactions.

\emph{Channel decomposition.}
For a given order $\pi$ of adding the polarization
channels, the contribution of channel $c$ to the reduction in the on-site interaction is the
difference between the interactions before and after
its inclusion.
The Shapley contribution is obtained by averaging
this difference over all possible orderings:
\begin{equation}
\Phi_c =
\frac{1}{N_c!}\sum_{\pi}
\left[
U_{\pi,c}^{\mathrm{before}}
-
U_{\pi,c}^{\mathrm{after}}
\right],
\label{eq:shapley}
\end{equation}
where $N_c$ is the number of polarization channels.
For the four channels considered here, the average
over 24 orderings is evaluated using the interactions
calculated for all 16 combinations of channels.
By construction, the contributions sum to the total
reduction, $\sum_c\Phi_c=\Delta U_{\ET}$.

For the decomposition of the difference between
weighted and band-selection exclusion, the reference
contains anion-related transitions with unit weights
and no ET--ET transitions.
The contributions are assigned to three players, the hybrid and
antibonding ET--ET channels and the change in
the anion-related transition weights from unity to
$1-p_{n\bm k}p_{m\bm k+\bm q}$, by averaging over their six orderings.
The decomposition depends on the channel classification
and reference prescription.
For Cl-$d_8$ at 127\,K, the reference, which classifies
states by majority character, differs from rank-based band
selection at four of the 75 $\bm k$ points, so that the three
contributions add up to 93\,\% of the model difference in
$\Delta U_{\ET}$ (90\,\% for $W_{b_1}$); the remaining 7\,\%
is not attributed. The shares quoted in Sec.~\ref{sec:channels}
are relative to the full model difference.

An alternative, exactly additive decomposition of the same
model, with $x$ the weighted and $y$ the band-selection
polarization, uses the Dyson resolvent identity,
\begin{equation}
W_y-W_x=-W_y(P_x-P_y)W_x,
\end{equation}
with $P_x-P_y$ split into the corresponding three components,
assigns 85--89\,\% of the on-site scheme difference
to the antibonding channel, consistent with the
Shapley analysis.

\emph{Numerical sensitivity.}
For Cl-$d_8$ at 15\,K, reducing $\delta$ from
0.1 to 0.05\,eV increases the model ratio
$W_{16}/W_{\ET}$ of $U_{\ET}$ by 3.6--4.2\,\% with weighted
exclusion, compared with at most 1\,\% with
band selection over the meshes examined.
The full cRPA calculation with $\delta=0.05$\,eV gives
increases of 4.0\,\% and 0.8\,\%, respectively.
Without broadening, the weighted result becomes
sensitive to the sampling of low-energy transitions
near the Fermi surface.
Point sampling on a $20\times12\times20$ mesh
without broadening overestimates the weighted
$\Delta U_{\ET}$ relative to RESPACK by
18--22\,\% when same-band transitions are omitted
and by 37--42\,\% when they are included.
The intersite reductions with band selection
are underestimated by 7--22\,\%.
With $\delta=0.1$\,eV on the same mesh, the weighted
$\Delta U_{\ET}$ is instead 3--14\,\% smaller than
the RESPACK result.
These results illustrate the numerical sensitivity
of the model, particularly for the antibonding-target
analysis in Appendix~\ref{app:mo}.

\emph{Band alignment.}
To examine the sensitivity to the relative band
positions, we shift the anion on-site energies
by $\Delta E$, keeping the hopping parameters
and $W_{16}$ fixed and adjusting the Fermi energy.
For $\Delta E=+0.1$ and $-0.1$\,eV, the ratio
$W_{16}/W_{\ET}$ for $U_{\ET}$ changes by
$+29$ and $-10\,\%$ with weighted exclusion
and by $+30$ and $-5\,\%$ with band selection,
respectively.
The ratio of the fractional reductions of
$W_{b_1}$ and $U_{\ET}$ remains within
1.33--1.45 for the upward shifts but decreases
to 0.8 (weighted) and 0.5 (band selection)
at $\Delta E=-0.1$\,eV.
These calculations illustrate the sensitivity
to band alignment within the model, rather than
predicting the interactions obtained with a
different exchange-correlation functional.

\section{Interaction mapping in the molecular-orbital limit}
\label{app:mo}

\emph{Molecular-orbital approximation.}
We approximate the antibonding dimer orbital by
$\phi_d=(\phi_1-\phi_2)/\sqrt{2}$, where $\phi_1$
and $\phi_2$ are the Wannier orbitals of the two
ET molecules and the sign of $\phi_2$ is chosen such that
$\langle\phi_1|H|\phi_2\rangle<0$, so that $\phi_d$ is the
antibonding combination. This fixes only the relative phase
of $\phi_1$ and $\phi_2$; with the opposite phase, the antibonding
orbital is $(\phi_1+\phi_2)/\sqrt{2}$ and the bond-charge term
enters Eq.~(\ref{eq:mo_full}) with the opposite sign, so that
$U_d$ is unchanged.
For real orbitals and a symmetric interaction kernel,
the corresponding on-site interaction is
\begin{equation}
U_d =
\frac{U_1+U_2+2W_{b_1}}{4}
+J_{b_1}
-\left[(11|12)+(22|12)\right],
\label{eq:mo_full}
\end{equation}
where
\begin{equation}
(ij|kl)=
\int d\bm r\,d\bm r'\,
\phi_i^*(\bm r)\phi_j(\bm r)
W(\bm r,\bm r')
\phi_k^*(\bm r')\phi_l(\bm r')
\end{equation}
denotes the Coulomb matrix element.
Equation~(\ref{eq:map}) assumes equivalent molecular
on-site interactions, $U_1=U_2=U_{\ET}$, and neglects
the direct exchange $J_{b_1}$ and the bond-charge
matrix elements.
The direct exchange is small ($J_{b_1}=4$--$5$\,meV),
whereas the bond-charge matrix elements are not
available from the RESPACK calculations.
For a positive-semidefinite interaction kernel,
the Cauchy--Schwarz inequality gives
$|(11|12)|\leq\sqrt{U_1J_{b_1}}$ and
$|(22|12)|\leq\sqrt{U_2J_{b_1}}$.
For equivalent molecules, the magnitude of their
sum is bounded by
$2\sqrt{U_{\ET}J_{b_1}}=0.14$--$0.18$\,eV.

\emph{Spatial extent of the dimer Wannier orbital.}
The molecular-orbital estimate of $U_d$ exceeds
the directly calculated dimer interaction by
49--55\,\% for 16orb, 31--36\,\% for band-selection
ET-target exclusion, and 12--17\,\% for weighted
ET-target exclusion.
The corresponding bare interaction is also
overestimated by 6.5--8.0\,\%.

For Br-$d_8$ at 127\,K, the expansion of the dimer
Wannier orbital in the 16-orbital basis gives
weights of 90.9\,\% on the two molecules forming
the dimer, 7.8\,\% on other ET molecules, and
1.3\,\% on anion orbitals.
Including these contributions using the available
density--density and exchange matrix elements
reduces the mapped interaction by 0.09--0.13\,eV
(approximately 10\,\%).
The remaining deviations from the dimer cRPA
interaction are 4--5\,\% for weighted exclusion,
approximately 20\,\% for band selection, and
36\,\% for 16orb.

For this structure, both Wannier sets are constructed from the same Bloch
states $|\psi_{n\bm k}\rangle$ on the $5\times3\times5$ mesh.
With $U^{X}_{nj}(\bm k)=\langle\psi_{n\bm k}|w^{X}_{j\bm k}\rangle$
for the dimer ($X=\mathrm{d}$) and 16-orbital ($X=16$) bases,
we evaluate
$M_{di}(\bm k)=\sum_n U^{\mathrm{d}\,*}_{nd}(\bm k)\,U^{16}_{ni}(\bm k)$
over the bands of the dimer window, which lies within the
16-orbital window at every $\bm k$; $\sum_i|M_{di}(\bm k)|^2\geq0.9998$.
The dimer hoppings are obtained from
$H^{\mathrm{d}}(\bm k)=M(\bm k)H^{16}(\bm k)M^{\dagger}(\bm k)$
at the mesh points and Fourier transformed without truncation;
the hoppings $t_a$ and $t_c$ agree with the dimer Wannier
values within 0.1\,meV, and all other hoppings within 0.3\,meV.
The remaining differences arise from the deviation of
$M(\bm k)M^{\dagger}(\bm k)$ from unity (at most $2\times10^{-4}$);
after L\"owdin orthonormalization of $M$, all matrix elements,
including the on-site energy, agree within 0.1\,meV.

The expansion coefficients
$c_{i\bm R}=N_k^{-1}\sum_{\bm k}e^{i\bm k\cdot\bm R}M^{*}_{di}(\bm k)$
are real up to a global phase, and the interaction is
evaluated as
$U_d\simeq\sum_{a,b}c_a^2c_b^2W_{ab}+2\sum_{a\neq b}c_a^2c_b^2J_{ab}$,
where $a=(i,\bm R)$, both sums run over ordered pairs, and
$W_{ab}=(aa|bb)$ (with $W_{aa}=U_a$) and $J_{ab}=(ab|ba)$ are the
density--density and exchange matrix elements of the corresponding
cRPA calculation in the 16-orbital basis.
The factor 2 accounts for the exchange and pair-hopping $(ab|ab)$
terms, which are equal for real orbitals and coefficients;
three- and four-index elements are omitted.
The exchange elements were computed only for lattice vectors
with $R_3=0$; the others are taken from symmetry-equivalent pairs.

This transformation does not include the full
four-index interaction tensor.
At the bare level, the expanded interaction
is 0.08--0.09\,eV smaller than the directly
calculated dimer value.
The difference may reflect contributions from
omitted matrix elements, whose screened values
cannot be inferred directly from their bare values.

\emph{Additional screening involving the bonding bands.}
Using the Wannier polarization model
(Appendix~\ref{app:toy}), we examine the additional
screening obtained by restricting the cRPA target
to the antibonding ET bands with band selection.
The calculation is performed without numerical
broadening on $10\times6\times10$ and
$20\times12\times20$ meshes.
The mapped $U_d$ decreases by 13--15\,\% relative
to the band-selection ET-target result of the same model.
For Br-$d_8$ at 127\,K, the mapped density--density
contribution to $U_d$ becomes 0.84--0.85\,eV,
compared with the dimer cRPA value of 0.816\,eV.
In contrast, the mapped interdimer interaction
$W_a$ remains 13--15\,\% larger than the dimer
cRPA value.
These comparisons are limited by the numerical
sensitivity of the unbroadened polarization model
and the incomplete interaction tensor.
The closer agreement obtained with weighted
ET-target exclusion does not establish its
superiority, since the direct dimer cRPA
calculation also uses weighted exclusion.
A quantitative comparison would require
additional cRPA calculations with the antibonding
ET bands as the target in the fixed 16-orbital
Wannier basis.

\emph{Dimensionless interaction scales.}
In the same approximation, the interdimer interaction
on the $a$ bond is mapped as
$W_a\simeq\frac14\sum_{i\in d,\,j\in d'}W_{ij}$,
the average of the four intermolecular density--density
interactions between the two dimers $d$ and $d'$.
Using Eq.~(\ref{eq:map}), this mapped  $W_a$, and the hopping $t_a$ from
the 16-orbital ET block, we estimate the effect
of the exclusion prescription on the dimensionless
interaction scales.
The difference between band selection and weighted
exclusion is approximately 0.16 in
$(U_d-W_a)/8|t_a|$ and 0.25--0.26 in
$U_d/8|t_a|$ across the five structures.
These correspond to 16--17\,\% and 15--16\,\%,
respectively, of the weighted-exclusion values.

\clearpage
\bibliography{references}

%apsrev4-2.bst 2019-01-14 (MD) hand-edited version of apsrev4-1.bst
%Control: key (0)
%Control: author (8) initials jnrlst
%Control: editor formatted (1) identically to author
%Control: production of article title (0) allowed
%Control: page (0) single
%Control: year (1) truncated
%Control: production of eprint (0) enabled
\begin{thebibliography}{49}%
\makeatletter
\providecommand \@ifxundefined [1]{%
 \@ifx{#1\undefined}
}%
\providecommand \@ifnum [1]{%
 \ifnum #1\expandafter \@firstoftwo
 \else \expandafter \@secondoftwo
 \fi
}%
\providecommand \@ifx [1]{%
 \ifx #1\expandafter \@firstoftwo
 \else \expandafter \@secondoftwo
 \fi
}%
\providecommand \natexlab [1]{#1}%
\providecommand \enquote  [1]{``#1''}%
\providecommand \bibnamefont  [1]{#1}%
\providecommand \bibfnamefont [1]{#1}%
\providecommand \citenamefont [1]{#1}%
\providecommand \href@noop [0]{\@secondoftwo}%
\providecommand \href [0]{\begingroup \@sanitize@url \@href}%
\providecommand \@href[1]{\@@startlink{#1}\@@href}%
\providecommand \@@href[1]{\endgroup#1\@@endlink}%
\providecommand \@sanitize@url [0]{\catcode `\\12\catcode `\$12\catcode
  `\&12\catcode `\#12\catcode `\^12\catcode `\_12\catcode `\%12\relax}%
\providecommand \@@startlink[1]{}%
\providecommand \@@endlink[0]{}%
\providecommand \url  [0]{\begingroup\@sanitize@url \@url }%
\providecommand \@url [1]{\endgroup\@href {#1}{\urlprefix }}%
\providecommand \urlprefix  [0]{URL }%
\providecommand \Eprint [0]{\href }%
\providecommand \doibase [0]{https://doi.org/}%
\providecommand \selectlanguage [0]{\@gobble}%
\providecommand \bibinfo  [0]{\@secondoftwo}%
\providecommand \bibfield  [0]{\@secondoftwo}%
\providecommand \translation [1]{[#1]}%
\providecommand \BibitemOpen [0]{}%
\providecommand \bibitemStop [0]{}%
\providecommand \bibitemNoStop [0]{.\EOS\space}%
\providecommand \EOS [0]{\spacefactor3000\relax}%
\providecommand \BibitemShut  [1]{\csname bibitem#1\endcsname}%
\let\auto@bib@innerbib\@empty
%</preamble>
\bibitem [{\citenamefont {Aryasetiawan}\ \emph {et~al.}(2004)\citenamefont
  {Aryasetiawan}, \citenamefont {Imada}, \citenamefont {Georges}, \citenamefont
  {Kotliar}, \citenamefont {Biermann},\ and\ \citenamefont
  {Lichtenstein}}]{Aryasetiawan2004}%
  \BibitemOpen
  \bibfield  {author} {\bibinfo {author} {\bibfnamefont {F.}~\bibnamefont
  {Aryasetiawan}}, \bibinfo {author} {\bibfnamefont {M.}~\bibnamefont {Imada}},
  \bibinfo {author} {\bibfnamefont {A.}~\bibnamefont {Georges}}, \bibinfo
  {author} {\bibfnamefont {G.}~\bibnamefont {Kotliar}}, \bibinfo {author}
  {\bibfnamefont {S.}~\bibnamefont {Biermann}},\ and\ \bibinfo {author}
  {\bibfnamefont {A.~I.}\ \bibnamefont {Lichtenstein}},\ }\bibfield  {title}
  {\bibinfo {title} {{Frequency-dependent local interactions and low-energy
  effective models from electronic structure calculations}},\ }\href
  {https://doi.org/10.1103/PhysRevB.70.195104} {\bibfield  {journal} {\bibinfo
  {journal} {Physical Review B}\ }\textbf {\bibinfo {volume} {70}},\ \bibinfo
  {pages} {195104} (\bibinfo {year} {2004})}\BibitemShut {NoStop}%
\bibitem [{\citenamefont {Miyake}\ \emph {et~al.}(2009)\citenamefont {Miyake},
  \citenamefont {Aryasetiawan},\ and\ \citenamefont {Imada}}]{Miyake2009}%
  \BibitemOpen
  \bibfield  {author} {\bibinfo {author} {\bibfnamefont {T.}~\bibnamefont
  {Miyake}}, \bibinfo {author} {\bibfnamefont {F.}~\bibnamefont
  {Aryasetiawan}},\ and\ \bibinfo {author} {\bibfnamefont {M.}~\bibnamefont
  {Imada}},\ }\bibfield  {title} {\bibinfo {title} {{Ab initio procedure for
  constructing effective models of correlated materials with entangled band
  structure}},\ }\href {https://doi.org/10.1103/PhysRevB.80.155134} {\bibfield
  {journal} {\bibinfo  {journal} {Physical Review B}\ }\textbf {\bibinfo
  {volume} {80}},\ \bibinfo {pages} {155134} (\bibinfo {year}
  {2009})}\BibitemShut {NoStop}%
\bibitem [{\citenamefont {Misawa}\ \emph {et~al.}(2020)\citenamefont {Misawa},
  \citenamefont {Yoshimi},\ and\ \citenamefont {Tsumuraya}}]{Misawa2020}%
  \BibitemOpen
  \bibfield  {author} {\bibinfo {author} {\bibfnamefont {T.}~\bibnamefont
  {Misawa}}, \bibinfo {author} {\bibfnamefont {K.}~\bibnamefont {Yoshimi}},\
  and\ \bibinfo {author} {\bibfnamefont {T.}~\bibnamefont {Tsumuraya}},\
  }\bibfield  {title} {\bibinfo {title} {{Electronic correlation and
  geometrical frustration in molecular solids: A systematic ab initio study of
  $\beta'$-$X$[Pd(dmit)$_2$]$_2$}},\ }\href
  {https://doi.org/10.1103/PhysRevResearch.2.032072} {\bibfield  {journal}
  {\bibinfo  {journal} {Physical Review Research}\ }\textbf {\bibinfo {volume}
  {2}},\ \bibinfo {pages} {032072} (\bibinfo {year} {2020})}\BibitemShut
  {NoStop}%
\bibitem [{\citenamefont {Yoshimi}\ \emph {et~al.}(2021)\citenamefont
  {Yoshimi}, \citenamefont {Tsumuraya},\ and\ \citenamefont
  {Misawa}}]{Yoshimi2021}%
  \BibitemOpen
  \bibfield  {author} {\bibinfo {author} {\bibfnamefont {K.}~\bibnamefont
  {Yoshimi}}, \bibinfo {author} {\bibfnamefont {T.}~\bibnamefont {Tsumuraya}},\
  and\ \bibinfo {author} {\bibfnamefont {T.}~\bibnamefont {Misawa}},\
  }\bibfield  {title} {\bibinfo {title} {{Ab initio derivation and exact
  diagonalization analysis of low-energy effective Hamiltonians for
  $\beta'$-$X$[Pd(dmit)$_2$]$_2$}},\ }\href
  {https://doi.org/10.1103/PhysRevResearch.3.043224} {\bibfield  {journal}
  {\bibinfo  {journal} {Physical Review Research}\ }\textbf {\bibinfo {volume}
  {3}},\ \bibinfo {pages} {043224} (\bibinfo {year} {2021})}\BibitemShut
  {NoStop}%
\bibitem [{\citenamefont {Ido}\ \emph {et~al.}(2022)\citenamefont {Ido},
  \citenamefont {Yoshimi}, \citenamefont {Misawa},\ and\ \citenamefont
  {Imada}}]{Ido2022}%
  \BibitemOpen
  \bibfield  {author} {\bibinfo {author} {\bibfnamefont {K.}~\bibnamefont
  {Ido}}, \bibinfo {author} {\bibfnamefont {K.}~\bibnamefont {Yoshimi}},
  \bibinfo {author} {\bibfnamefont {T.}~\bibnamefont {Misawa}},\ and\ \bibinfo
  {author} {\bibfnamefont {M.}~\bibnamefont {Imada}},\ }\bibfield  {title}
  {\bibinfo {title} {Unconventional dual {1D}--{2D} quantum spin liquid
  revealed by ab initio studies on organic solids family},\ }\href
  {https://doi.org/10.1038/s41535-022-00452-8} {\bibfield  {journal} {\bibinfo
  {journal} {npj Quantum Materials}\ }\textbf {\bibinfo {volume} {7}},\
  \bibinfo {pages} {48} (\bibinfo {year} {2022})}\BibitemShut {NoStop}%
\bibitem [{\citenamefont {Yoshimi}\ \emph {et~al.}(2023)\citenamefont
  {Yoshimi}, \citenamefont {Misawa}, \citenamefont {Tsumuraya},\ and\
  \citenamefont {Seo}}]{Yoshimi2023}%
  \BibitemOpen
  \bibfield  {author} {\bibinfo {author} {\bibfnamefont {K.}~\bibnamefont
  {Yoshimi}}, \bibinfo {author} {\bibfnamefont {T.}~\bibnamefont {Misawa}},
  \bibinfo {author} {\bibfnamefont {T.}~\bibnamefont {Tsumuraya}},\ and\
  \bibinfo {author} {\bibfnamefont {H.}~\bibnamefont {Seo}},\ }\bibfield
  {title} {\bibinfo {title} {Comprehensive ab initio investigation of the phase
  diagram of quasi-one-dimensional molecular solids},\ }\href
  {https://doi.org/10.1103/PhysRevLett.131.036401} {\bibfield  {journal}
  {\bibinfo  {journal} {Physical Review Letters}\ }\textbf {\bibinfo {volume}
  {131}},\ \bibinfo {pages} {036401} (\bibinfo {year} {2023})}\BibitemShut
  {NoStop}%
\bibitem [{\citenamefont {Ohki}\ \emph {et~al.}(2022)\citenamefont {Ohki},
  \citenamefont {Yoshimi},\ and\ \citenamefont {Kobayashi}}]{Ohki2022}%
  \BibitemOpen
  \bibfield  {author} {\bibinfo {author} {\bibfnamefont {D.}~\bibnamefont
  {Ohki}}, \bibinfo {author} {\bibfnamefont {K.}~\bibnamefont {Yoshimi}},\ and\
  \bibinfo {author} {\bibfnamefont {A.}~\bibnamefont {Kobayashi}},\ }\bibfield
  {title} {\bibinfo {title} {{Interaction-induced quantum spin Hall insulator
  in the organic Dirac electron system $\alpha$-(BEDT-TSeF)$_2$I$_3$}},\ }\href
  {https://doi.org/10.1103/PhysRevB.105.205123} {\bibfield  {journal} {\bibinfo
   {journal} {Physical Review B}\ }\textbf {\bibinfo {volume} {105}},\ \bibinfo
  {pages} {205123} (\bibinfo {year} {2022})}\BibitemShut {NoStop}%
\bibitem [{\citenamefont {Ohki}\ \emph {et~al.}(2023)\citenamefont {Ohki},
  \citenamefont {Yoshimi}, \citenamefont {Kobayashi},\ and\ \citenamefont
  {Misawa}}]{Ohki2023}%
  \BibitemOpen
  \bibfield  {author} {\bibinfo {author} {\bibfnamefont {D.}~\bibnamefont
  {Ohki}}, \bibinfo {author} {\bibfnamefont {K.}~\bibnamefont {Yoshimi}},
  \bibinfo {author} {\bibfnamefont {A.}~\bibnamefont {Kobayashi}},\ and\
  \bibinfo {author} {\bibfnamefont {T.}~\bibnamefont {Misawa}},\ }\bibfield
  {title} {\bibinfo {title} {{Gap opening mechanism for correlated Dirac
  electrons in organic compounds $\alpha$-(BEDT-TTF)$_2$I$_3$ and
  $\alpha$-(BEDT-TSeF)$_2$I$_3$}},\ }\href
  {https://doi.org/10.1103/PhysRevB.107.L041108} {\bibfield  {journal}
  {\bibinfo  {journal} {Physical Review B}\ }\textbf {\bibinfo {volume}
  {107}},\ \bibinfo {pages} {L041108} (\bibinfo {year} {2023})}\BibitemShut
  {NoStop}%
\bibitem [{\citenamefont {Kawamura}\ \emph {et~al.}(2024)\citenamefont
  {Kawamura}, \citenamefont {Yoshimi}, \citenamefont {Hashimoto}, \citenamefont
  {Kobayashi},\ and\ \citenamefont {Misawa}}]{Kawamura2024}%
  \BibitemOpen
  \bibfield  {author} {\bibinfo {author} {\bibfnamefont {T.}~\bibnamefont
  {Kawamura}}, \bibinfo {author} {\bibfnamefont {K.}~\bibnamefont {Yoshimi}},
  \bibinfo {author} {\bibfnamefont {K.}~\bibnamefont {Hashimoto}}, \bibinfo
  {author} {\bibfnamefont {A.}~\bibnamefont {Kobayashi}},\ and\ \bibinfo
  {author} {\bibfnamefont {T.}~\bibnamefont {Misawa}},\ }\bibfield  {title}
  {\bibinfo {title} {{Compensated Ferrimagnets with Colossal Spin Splitting in
  Organic Compounds}},\ }\href {https://doi.org/10.1103/PhysRevLett.132.156502}
  {\bibfield  {journal} {\bibinfo  {journal} {Physical Review Letters}\
  }\textbf {\bibinfo {volume} {132}},\ \bibinfo {pages} {156502} (\bibinfo
  {year} {2024})}\BibitemShut {NoStop}%
\bibitem [{\citenamefont {Itoi}\ \emph {et~al.}(2024)\citenamefont {Itoi},
  \citenamefont {Yoshimi}, \citenamefont {Ma}, \citenamefont {Misawa},
  \citenamefont {Tsumuraya}, \citenamefont {Bhoi}, \citenamefont {Komatsu},
  \citenamefont {Mori}, \citenamefont {Uwatoko},\ and\ \citenamefont
  {Seo}}]{Itoi2024}%
  \BibitemOpen
  \bibfield  {author} {\bibinfo {author} {\bibfnamefont {M.}~\bibnamefont
  {Itoi}}, \bibinfo {author} {\bibfnamefont {K.}~\bibnamefont {Yoshimi}},
  \bibinfo {author} {\bibfnamefont {H.}~\bibnamefont {Ma}}, \bibinfo {author}
  {\bibfnamefont {T.}~\bibnamefont {Misawa}}, \bibinfo {author} {\bibfnamefont
  {T.}~\bibnamefont {Tsumuraya}}, \bibinfo {author} {\bibfnamefont
  {D.}~\bibnamefont {Bhoi}}, \bibinfo {author} {\bibfnamefont {T.}~\bibnamefont
  {Komatsu}}, \bibinfo {author} {\bibfnamefont {H.}~\bibnamefont {Mori}},
  \bibinfo {author} {\bibfnamefont {Y.}~\bibnamefont {Uwatoko}},\ and\ \bibinfo
  {author} {\bibfnamefont {H.}~\bibnamefont {Seo}},\ }\bibfield  {title}
  {\bibinfo {title} {{Combined x-ray diffraction, electrical resistivity, and
  ab initio study of (TMTTF)$_2$PF$_6$ under pressure: Implications for the
  unified phase diagram}},\ }\href
  {https://doi.org/10.1103/PhysRevResearch.6.043308} {\bibfield  {journal}
  {\bibinfo  {journal} {Physical Review Research}\ }\textbf {\bibinfo {volume}
  {6}},\ \bibinfo {pages} {043308} (\bibinfo {year} {2024})}\BibitemShut
  {NoStop}%
\bibitem [{\citenamefont {Kanoda}\ and\ \citenamefont
  {Kato}(2011)}]{Kanoda2011}%
  \BibitemOpen
  \bibfield  {author} {\bibinfo {author} {\bibfnamefont {K.}~\bibnamefont
  {Kanoda}}\ and\ \bibinfo {author} {\bibfnamefont {R.}~\bibnamefont {Kato}},\
  }\bibfield  {title} {\bibinfo {title} {{Mott Physics in Organic Conductors
  with Triangular Lattices}},\ }\href
  {https://doi.org/10.1146/annurev-conmatphys-062910-140521} {\bibfield
  {journal} {\bibinfo  {journal} {Annual Review of Condensed Matter Physics}\
  }\textbf {\bibinfo {volume} {2}},\ \bibinfo {pages} {167} (\bibinfo {year}
  {2011})}\BibitemShut {NoStop}%
\bibitem [{\citenamefont {Powell}\ and\ \citenamefont
  {McKenzie}(2011)}]{Powell2011}%
  \BibitemOpen
  \bibfield  {author} {\bibinfo {author} {\bibfnamefont {B.~J.}\ \bibnamefont
  {Powell}}\ and\ \bibinfo {author} {\bibfnamefont {R.~H.}\ \bibnamefont
  {McKenzie}},\ }\bibfield  {title} {\bibinfo {title} {Quantum frustration in
  organic {M}ott insulators: from spin liquids to unconventional
  superconductors},\ }\href {https://doi.org/10.1088/0034-4885/74/5/056501}
  {\bibfield  {journal} {\bibinfo  {journal} {Reports on Progress in Physics}\
  }\textbf {\bibinfo {volume} {74}},\ \bibinfo {pages} {056501} (\bibinfo
  {year} {2011})}\BibitemShut {NoStop}%
\bibitem [{\citenamefont {Kino}\ and\ \citenamefont
  {Fukuyama}(1996)}]{Kino1996}%
  \BibitemOpen
  \bibfield  {author} {\bibinfo {author} {\bibfnamefont {H.}~\bibnamefont
  {Kino}}\ and\ \bibinfo {author} {\bibfnamefont {H.}~\bibnamefont
  {Fukuyama}},\ }\bibfield  {title} {\bibinfo {title} {Phase diagram of
  two-dimensional organic conductors: {(BEDT-TTF)$_2X$}},\ }\href
  {https://doi.org/10.1143/JPSJ.65.2158} {\bibfield  {journal} {\bibinfo
  {journal} {Journal of the Physical Society of Japan}\ }\textbf {\bibinfo
  {volume} {65}},\ \bibinfo {pages} {2158} (\bibinfo {year}
  {1996})}\BibitemShut {NoStop}%
\bibitem [{\citenamefont {Kandpal}\ \emph {et~al.}(2009)\citenamefont
  {Kandpal}, \citenamefont {Opahle}, \citenamefont {Zhang}, \citenamefont
  {Jeschke},\ and\ \citenamefont {Valent{\'\i}}}]{Kandpal2009}%
  \BibitemOpen
  \bibfield  {author} {\bibinfo {author} {\bibfnamefont {H.~C.}\ \bibnamefont
  {Kandpal}}, \bibinfo {author} {\bibfnamefont {I.}~\bibnamefont {Opahle}},
  \bibinfo {author} {\bibfnamefont {Y.-Z.}\ \bibnamefont {Zhang}}, \bibinfo
  {author} {\bibfnamefont {H.~O.}\ \bibnamefont {Jeschke}},\ and\ \bibinfo
  {author} {\bibfnamefont {R.}~\bibnamefont {Valent{\'\i}}},\ }\bibfield
  {title} {\bibinfo {title} {{Revision of Model Parameters for $\kappa$-Type
  Charge Transfer Salts: An Ab Initio Study}},\ }\href
  {https://doi.org/10.1103/PhysRevLett.103.067004} {\bibfield  {journal}
  {\bibinfo  {journal} {Physical Review Letters}\ }\textbf {\bibinfo {volume}
  {103}},\ \bibinfo {pages} {067004} (\bibinfo {year} {2009})}\BibitemShut
  {NoStop}%
\bibitem [{\citenamefont {Jeschke}\ \emph {et~al.}(2012)\citenamefont
  {Jeschke}, \citenamefont {de~Souza}, \citenamefont {Valent{\'i}},
  \citenamefont {Manna}, \citenamefont {Lang},\ and\ \citenamefont
  {Schlueter}}]{Jeschke2012}%
  \BibitemOpen
  \bibfield  {author} {\bibinfo {author} {\bibfnamefont {H.~O.}\ \bibnamefont
  {Jeschke}}, \bibinfo {author} {\bibfnamefont {M.}~\bibnamefont {de~Souza}},
  \bibinfo {author} {\bibfnamefont {R.}~\bibnamefont {Valent{\'i}}}, \bibinfo
  {author} {\bibfnamefont {R.~S.}\ \bibnamefont {Manna}}, \bibinfo {author}
  {\bibfnamefont {M.}~\bibnamefont {Lang}},\ and\ \bibinfo {author}
  {\bibfnamefont {J.~A.}\ \bibnamefont {Schlueter}},\ }\bibfield  {title}
  {\bibinfo {title} {Temperature dependence of structural and electronic
  properties of the spin-liquid candidate
  $\kappa$-{(BEDT-TTF)$_2$Cu$_2$(CN)$_3$}},\ }\href
  {https://doi.org/10.1103/PhysRevB.85.035125} {\bibfield  {journal} {\bibinfo
  {journal} {Physical Review B}\ }\textbf {\bibinfo {volume} {85}},\ \bibinfo
  {pages} {035125} (\bibinfo {year} {2012})}\BibitemShut {NoStop}%
\bibitem [{\citenamefont {Koretsune}\ and\ \citenamefont
  {Hotta}(2014)}]{Koretsune2014}%
  \BibitemOpen
  \bibfield  {author} {\bibinfo {author} {\bibfnamefont {T.}~\bibnamefont
  {Koretsune}}\ and\ \bibinfo {author} {\bibfnamefont {C.}~\bibnamefont
  {Hotta}},\ }\bibfield  {title} {\bibinfo {title} {Evaluating model parameters
  of the $\kappa$- and $\beta'$-type {M}ott insulating organic solids},\ }\href
  {https://doi.org/10.1103/PhysRevB.89.045102} {\bibfield  {journal} {\bibinfo
  {journal} {Physical Review B}\ }\textbf {\bibinfo {volume} {89}},\ \bibinfo
  {pages} {045102} (\bibinfo {year} {2014})}\BibitemShut {NoStop}%
\bibitem [{\citenamefont {Guterding}\ \emph {et~al.}(2016)\citenamefont
  {Guterding}, \citenamefont {Altmeyer}, \citenamefont {Jeschke},\ and\
  \citenamefont {Valentí}}]{Guterding2016}%
  \BibitemOpen
  \bibfield  {author} {\bibinfo {author} {\bibfnamefont {D.}~\bibnamefont
  {Guterding}}, \bibinfo {author} {\bibfnamefont {M.}~\bibnamefont {Altmeyer}},
  \bibinfo {author} {\bibfnamefont {H.~O.}\ \bibnamefont {Jeschke}},\ and\
  \bibinfo {author} {\bibfnamefont {R.}~\bibnamefont {Valentí}},\ }\bibfield
  {title} {\bibinfo {title} {Near-degeneracy of extended $s+d_{x^2-y^2}$ and
  $d_{xy}$ order parameters in quasi-two-dimensional organic superconductors},\
  }\href {https://doi.org/10.1103/PhysRevB.94.024515} {\bibfield  {journal}
  {\bibinfo  {journal} {Physical Review B}\ }\textbf {\bibinfo {volume} {94}},\
  \bibinfo {pages} {024515} (\bibinfo {year} {2016})}\BibitemShut {NoStop}%
\bibitem [{\citenamefont {Jacko}\ \emph {et~al.}(2020)\citenamefont {Jacko},
  \citenamefont {Kenny},\ and\ \citenamefont {Powell}}]{Jacko2020}%
  \BibitemOpen
  \bibfield  {author} {\bibinfo {author} {\bibfnamefont {A.~C.}\ \bibnamefont
  {Jacko}}, \bibinfo {author} {\bibfnamefont {E.~P.}\ \bibnamefont {Kenny}},\
  and\ \bibinfo {author} {\bibfnamefont {B.~J.}\ \bibnamefont {Powell}},\
  }\bibfield  {title} {\bibinfo {title} {Interplay of dipoles and spins in
  $\kappa$-{(BEDT-TTF)$_2X$}, where {$X$ = Hg(SCN)$_2$Cl, Hg(SCN)$_2$Br,
  Cu[N(CN)$_2$]Cl, Cu[N(CN)$_2$]Br}, and {Ag$_2$(CN)$_3$}},\ }\href
  {https://doi.org/10.1103/PhysRevB.101.125110} {\bibfield  {journal} {\bibinfo
   {journal} {Physical Review B}\ }\textbf {\bibinfo {volume} {101}},\ \bibinfo
  {pages} {125110} (\bibinfo {year} {2020})}\BibitemShut {NoStop}%
\bibitem [{\citenamefont {Nakamura}\ \emph {et~al.}(2009)\citenamefont
  {Nakamura}, \citenamefont {Yoshimoto}, \citenamefont {Kosugi}, \citenamefont
  {Arita},\ and\ \citenamefont {Imada}}]{Nakamura2009}%
  \BibitemOpen
  \bibfield  {author} {\bibinfo {author} {\bibfnamefont {K.}~\bibnamefont
  {Nakamura}}, \bibinfo {author} {\bibfnamefont {Y.}~\bibnamefont {Yoshimoto}},
  \bibinfo {author} {\bibfnamefont {T.}~\bibnamefont {Kosugi}}, \bibinfo
  {author} {\bibfnamefont {R.}~\bibnamefont {Arita}},\ and\ \bibinfo {author}
  {\bibfnamefont {M.}~\bibnamefont {Imada}},\ }\bibfield  {title} {\bibinfo
  {title} {Ab initio derivation of low-energy model for $\kappa$-{ET} type
  organic conductors},\ }\href {https://doi.org/10.1143/JPSJ.78.083710}
  {\bibfield  {journal} {\bibinfo  {journal} {Journal of the Physical Society
  of Japan}\ }\textbf {\bibinfo {volume} {78}},\ \bibinfo {pages} {083710}
  (\bibinfo {year} {2009})}\BibitemShut {NoStop}%
\bibitem [{\citenamefont {Nakamura}\ \emph {et~al.}(2010)\citenamefont
  {Nakamura}, \citenamefont {Yoshimoto}, \citenamefont {Nohara},\ and\
  \citenamefont {Imada}}]{Nakamura2010}%
  \BibitemOpen
  \bibfield  {author} {\bibinfo {author} {\bibfnamefont {K.}~\bibnamefont
  {Nakamura}}, \bibinfo {author} {\bibfnamefont {Y.}~\bibnamefont {Yoshimoto}},
  \bibinfo {author} {\bibfnamefont {Y.}~\bibnamefont {Nohara}},\ and\ \bibinfo
  {author} {\bibfnamefont {M.}~\bibnamefont {Imada}},\ }\bibfield  {title}
  {\bibinfo {title} {Ab initio low-dimensional physics opened up by dimensional
  downfolding: Application to {LaFeAsO}},\ }\href
  {https://doi.org/10.1143/JPSJ.79.123708} {\bibfield  {journal} {\bibinfo
  {journal} {Journal of the Physical Society of Japan}\ }\textbf {\bibinfo
  {volume} {79}},\ \bibinfo {pages} {123708} (\bibinfo {year}
  {2010})}\BibitemShut {NoStop}%
\bibitem [{\citenamefont {Nakamura}\ \emph {et~al.}(2012)\citenamefont
  {Nakamura}, \citenamefont {Yoshimoto},\ and\ \citenamefont
  {Imada}}]{Nakamura2012}%
  \BibitemOpen
  \bibfield  {author} {\bibinfo {author} {\bibfnamefont {K.}~\bibnamefont
  {Nakamura}}, \bibinfo {author} {\bibfnamefont {Y.}~\bibnamefont
  {Yoshimoto}},\ and\ \bibinfo {author} {\bibfnamefont {M.}~\bibnamefont
  {Imada}},\ }\bibfield  {title} {\bibinfo {title} {Ab initio two-dimensional
  multiband low-energy models of {EtMe$_3$Sb[Pd(dmit)$_2$]$_2$} and
  $\kappa$-{(BEDT-TTF)$_2$Cu(NCS)$_2$} with comparisons to single-band
  models},\ }\href {https://doi.org/10.1103/PhysRevB.86.205117} {\bibfield
  {journal} {\bibinfo  {journal} {Physical Review B}\ }\textbf {\bibinfo
  {volume} {86}},\ \bibinfo {pages} {205117} (\bibinfo {year}
  {2012})}\BibitemShut {NoStop}%
\bibitem [{\citenamefont {Shinaoka}\ \emph {et~al.}(2012)\citenamefont
  {Shinaoka}, \citenamefont {Misawa}, \citenamefont {Nakamura},\ and\
  \citenamefont {Imada}}]{Shinaoka2012}%
  \BibitemOpen
  \bibfield  {author} {\bibinfo {author} {\bibfnamefont {H.}~\bibnamefont
  {Shinaoka}}, \bibinfo {author} {\bibfnamefont {T.}~\bibnamefont {Misawa}},
  \bibinfo {author} {\bibfnamefont {K.}~\bibnamefont {Nakamura}},\ and\
  \bibinfo {author} {\bibfnamefont {M.}~\bibnamefont {Imada}},\ }\bibfield
  {title} {\bibinfo {title} {Mott transition and phase diagram of
  $\kappa$-{(BEDT-TTF)$_2$Cu(NCS)$_2$} studied by two-dimensional model derived
  from ab initio method},\ }\href {https://doi.org/10.1143/JPSJ.81.034701}
  {\bibfield  {journal} {\bibinfo  {journal} {Journal of the Physical Society
  of Japan}\ }\textbf {\bibinfo {volume} {81}},\ \bibinfo {pages} {034701}
  (\bibinfo {year} {2012})}\BibitemShut {NoStop}%
\bibitem [{\citenamefont {Scriven}\ and\ \citenamefont
  {Powell}(2009{\natexlab{a}})}]{ScrivenPowell2009JCP}%
  \BibitemOpen
  \bibfield  {author} {\bibinfo {author} {\bibfnamefont {E.}~\bibnamefont
  {Scriven}}\ and\ \bibinfo {author} {\bibfnamefont {B.~J.}\ \bibnamefont
  {Powell}},\ }\bibfield  {title} {\bibinfo {title} {Toward the parametrization
  of the {H}ubbard model for salts of bis(ethylenedithio)tetrathiafulvalene: A
  density functional study of isolated molecules},\ }\href
  {https://doi.org/10.1063/1.3080543} {\bibfield  {journal} {\bibinfo
  {journal} {The Journal of Chemical Physics}\ }\textbf {\bibinfo {volume}
  {130}},\ \bibinfo {pages} {104508} (\bibinfo {year}
  {2009}{\natexlab{a}})}\BibitemShut {NoStop}%
\bibitem [{\citenamefont {Scriven}\ and\ \citenamefont
  {Powell}(2009{\natexlab{b}})}]{ScrivenPowell2009PRB}%
  \BibitemOpen
  \bibfield  {author} {\bibinfo {author} {\bibfnamefont {E.}~\bibnamefont
  {Scriven}}\ and\ \bibinfo {author} {\bibfnamefont {B.~J.}\ \bibnamefont
  {Powell}},\ }\bibfield  {title} {\bibinfo {title} {Effective {C}oulomb
  interactions within {BEDT-TTF} dimers},\ }\href
  {https://doi.org/10.1103/PhysRevB.80.205107} {\bibfield  {journal} {\bibinfo
  {journal} {Physical Review B}\ }\textbf {\bibinfo {volume} {80}},\ \bibinfo
  {pages} {205107} (\bibinfo {year} {2009}{\natexlab{b}})}\BibitemShut
  {NoStop}%
\bibitem [{\citenamefont {{\c{S}}a{\c{s}}{\i}o{\u{g}}lu}\ \emph
  {et~al.}(2011)\citenamefont {{\c{S}}a{\c{s}}{\i}o{\u{g}}lu}, \citenamefont
  {Friedrich},\ and\ \citenamefont {Bl{\"u}gel}}]{Sasioglu2011}%
  \BibitemOpen
  \bibfield  {author} {\bibinfo {author} {\bibfnamefont {E.}~\bibnamefont
  {{\c{S}}a{\c{s}}{\i}o{\u{g}}lu}}, \bibinfo {author} {\bibfnamefont
  {C.}~\bibnamefont {Friedrich}},\ and\ \bibinfo {author} {\bibfnamefont
  {S.}~\bibnamefont {Bl{\"u}gel}},\ }\bibfield  {title} {\bibinfo {title}
  {{Effective Coulomb interaction in transition metals from constrained
  random-phase approximation}},\ }\href
  {https://doi.org/10.1103/PhysRevB.83.121101} {\bibfield  {journal} {\bibinfo
  {journal} {Physical Review B}\ }\textbf {\bibinfo {volume} {83}},\ \bibinfo
  {pages} {121101} (\bibinfo {year} {2011})}\BibitemShut {NoStop}%
\bibitem [{\citenamefont {Shih}\ \emph {et~al.}(2012)\citenamefont {Shih},
  \citenamefont {Zhang}, \citenamefont {Zhang},\ and\ \citenamefont
  {Zhang}}]{Shih2012}%
  \BibitemOpen
  \bibfield  {author} {\bibinfo {author} {\bibfnamefont {B.-C.}\ \bibnamefont
  {Shih}}, \bibinfo {author} {\bibfnamefont {Y.}~\bibnamefont {Zhang}},
  \bibinfo {author} {\bibfnamefont {W.}~\bibnamefont {Zhang}},\ and\ \bibinfo
  {author} {\bibfnamefont {P.}~\bibnamefont {Zhang}},\ }\bibfield  {title}
  {\bibinfo {title} {Screened {C}oulomb interaction of localized electrons in
  solids from first principles},\ }\href
  {https://doi.org/10.1103/PhysRevB.85.045132} {\bibfield  {journal} {\bibinfo
  {journal} {Physical Review B}\ }\textbf {\bibinfo {volume} {85}},\ \bibinfo
  {pages} {045132} (\bibinfo {year} {2012})}\BibitemShut {NoStop}%
\bibitem [{\citenamefont {Kaltak}\ \emph {et~al.}(2025)\citenamefont {Kaltak},
  \citenamefont {Hampel}, \citenamefont {Schlipf}, \citenamefont {Reddy},
  \citenamefont {Kim},\ and\ \citenamefont {Kresse}}]{Kaltak2025spectral}%
  \BibitemOpen
  \bibfield  {author} {\bibinfo {author} {\bibfnamefont {M.}~\bibnamefont
  {Kaltak}}, \bibinfo {author} {\bibfnamefont {A.}~\bibnamefont {Hampel}},
  \bibinfo {author} {\bibfnamefont {M.}~\bibnamefont {Schlipf}}, \bibinfo
  {author} {\bibfnamefont {I.~R.}\ \bibnamefont {Reddy}}, \bibinfo {author}
  {\bibfnamefont {B.}~\bibnamefont {Kim}},\ and\ \bibinfo {author}
  {\bibfnamefont {G.}~\bibnamefont {Kresse}},\ }\bibfield  {title} {\bibinfo
  {title} {Constrained random phase approximation: The spectral method},\
  }\href {https://doi.org/10.1103/m3gh-g6r6} {\bibfield  {journal} {\bibinfo
  {journal} {Phys. Rev. B}\ }\textbf {\bibinfo {volume} {112}},\ \bibinfo
  {pages} {245102} (\bibinfo {year} {2025})}\BibitemShut {NoStop}%
\bibitem [{\citenamefont {Reddy}\ \emph {et~al.}(2025)\citenamefont {Reddy},
  \citenamefont {Kaltak},\ and\ \citenamefont {Kim}}]{Reddy2025}%
  \BibitemOpen
  \bibfield  {author} {\bibinfo {author} {\bibfnamefont {I.~R.}\ \bibnamefont
  {Reddy}}, \bibinfo {author} {\bibfnamefont {M.}~\bibnamefont {Kaltak}},\ and\
  \bibinfo {author} {\bibfnamefont {B.}~\bibnamefont {Kim}},\ }\bibfield
  {title} {\bibinfo {title} {Comparative analysis of methods for calculating
  {Hubbard} parameters using {cRPA}},\ }\href
  {https://doi.org/10.1103/PhysRevB.111.195144} {\bibfield  {journal} {\bibinfo
   {journal} {Phys. Rev. B}\ }\textbf {\bibinfo {volume} {111}},\ \bibinfo
  {pages} {195144} (\bibinfo {year} {2025})}\BibitemShut {NoStop}%
\bibitem [{\citenamefont {Carta}\ \emph {et~al.}(2026)\citenamefont {Carta},
  \citenamefont {Timrov}, \citenamefont {Beck},\ and\ \citenamefont
  {Ederer}}]{Carta2026}%
  \BibitemOpen
  \bibfield  {author} {\bibinfo {author} {\bibfnamefont {A.}~\bibnamefont
  {Carta}}, \bibinfo {author} {\bibfnamefont {I.}~\bibnamefont {Timrov}},
  \bibinfo {author} {\bibfnamefont {S.}~\bibnamefont {Beck}},\ and\ \bibinfo
  {author} {\bibfnamefont {C.}~\bibnamefont {Ederer}},\ }\bibfield  {title}
  {\bibinfo {title} {Bridging constrained random-phase approximation and linear
  response theory for computing {Hubbard} parameters},\ }\href
  {https://doi.org/10.1103/nkm7-wycf} {\bibfield  {journal} {\bibinfo
  {journal} {Phys. Rev. Lett.}\ }\textbf {\bibinfo {volume} {137}},\ \bibinfo
  {pages} {046503} (\bibinfo {year} {2026})}\BibitemShut {NoStop}%
\bibitem [{\citenamefont {Amadon}\ \emph {et~al.}(2014)\citenamefont {Amadon},
  \citenamefont {Applencourt},\ and\ \citenamefont {Bruneval}}]{Amadon2014}%
  \BibitemOpen
  \bibfield  {author} {\bibinfo {author} {\bibfnamefont {B.}~\bibnamefont
  {Amadon}}, \bibinfo {author} {\bibfnamefont {T.}~\bibnamefont
  {Applencourt}},\ and\ \bibinfo {author} {\bibfnamefont {F.}~\bibnamefont
  {Bruneval}},\ }\bibfield  {title} {\bibinfo {title} {Screened {Coulomb}
  interaction calculations: {cRPA} implementation and applications to dynamical
  screening and self-consistency in uranium dioxide and cerium},\ }\href
  {https://doi.org/10.1103/PhysRevB.89.125110} {\bibfield  {journal} {\bibinfo
  {journal} {Phys. Rev. B}\ }\textbf {\bibinfo {volume} {89}},\ \bibinfo
  {pages} {125110} (\bibinfo {year} {2014})}\BibitemShut {NoStop}%
\bibitem [{\citenamefont {Merkel}\ and\ \citenamefont
  {Ederer}(2024)}]{Merkel2024}%
  \BibitemOpen
  \bibfield  {author} {\bibinfo {author} {\bibfnamefont {M.~E.}\ \bibnamefont
  {Merkel}}\ and\ \bibinfo {author} {\bibfnamefont {C.}~\bibnamefont
  {Ederer}},\ }\bibfield  {title} {\bibinfo {title} {Calculation of screened
  {Coulomb} interaction parameters for the charge-disproportionated insulator
  {CaFeO$_3$}},\ }\href {https://doi.org/10.1103/PhysRevResearch.6.013230}
  {\bibfield  {journal} {\bibinfo  {journal} {Phys. Rev. Res.}\ }\textbf
  {\bibinfo {volume} {6}},\ \bibinfo {pages} {013230} (\bibinfo {year}
  {2024})}\BibitemShut {NoStop}%
\bibitem [{\citenamefont {Vaugier}\ \emph {et~al.}(2012)\citenamefont
  {Vaugier}, \citenamefont {Jiang},\ and\ \citenamefont
  {Biermann}}]{Vaugier2012}%
  \BibitemOpen
  \bibfield  {author} {\bibinfo {author} {\bibfnamefont {L.}~\bibnamefont
  {Vaugier}}, \bibinfo {author} {\bibfnamefont {H.}~\bibnamefont {Jiang}},\
  and\ \bibinfo {author} {\bibfnamefont {S.}~\bibnamefont {Biermann}},\
  }\bibfield  {title} {\bibinfo {title} {{H}ubbard {$U$} and {H}und exchange
  {$J$} in transition metal oxides: Screening versus localization trends from
  constrained random phase approximation},\ }\href
  {https://doi.org/10.1103/PhysRevB.86.165105} {\bibfield  {journal} {\bibinfo
  {journal} {Physical Review B}\ }\textbf {\bibinfo {volume} {86}},\ \bibinfo
  {pages} {165105} (\bibinfo {year} {2012})}\BibitemShut {NoStop}%
\bibitem [{\citenamefont {Schultz}\ \emph {et~al.}(1991)\citenamefont
  {Schultz}, \citenamefont {Beno}, \citenamefont {Geiser}, \citenamefont
  {Wang}, \citenamefont {Kini}, \citenamefont {Williams},\ and\ \citenamefont
  {Whangbo}}]{Schultz1991}%
  \BibitemOpen
  \bibfield  {author} {\bibinfo {author} {\bibfnamefont {A.~J.}\ \bibnamefont
  {Schultz}}, \bibinfo {author} {\bibfnamefont {M.~A.}\ \bibnamefont {Beno}},
  \bibinfo {author} {\bibfnamefont {U.}~\bibnamefont {Geiser}}, \bibinfo
  {author} {\bibfnamefont {H.~H.}\ \bibnamefont {Wang}}, \bibinfo {author}
  {\bibfnamefont {A.~M.}\ \bibnamefont {Kini}}, \bibinfo {author}
  {\bibfnamefont {J.~M.}\ \bibnamefont {Williams}},\ and\ \bibinfo {author}
  {\bibfnamefont {M.-H.}\ \bibnamefont {Whangbo}},\ }\bibfield  {title}
  {\bibinfo {title} {Single-crystal x-ray and neutron diffraction
  investigations of the temperature dependence of the structure of the $t_c =
  10$ k organic superconductor $\kappa$-(et)$_2$cu(ncs)$_2$},\ }\href
  {https://doi.org/10.1016/0022-4596(91)90201-R} {\bibfield  {journal}
  {\bibinfo  {journal} {Journal of Solid State Chemistry}\ }\textbf {\bibinfo
  {volume} {94}},\ \bibinfo {pages} {352} (\bibinfo {year} {1991})}\BibitemShut
  {NoStop}%
\bibitem [{\citenamefont {Geiser}\ \emph {et~al.}(1991)\citenamefont {Geiser},
  \citenamefont {Wang}, \citenamefont {Carlson}, \citenamefont {Williams},
  \citenamefont {Charlier}, \citenamefont {Heindl}, \citenamefont {Yaconi},
  \citenamefont {Love},\ and\ \citenamefont {Lathrop}}]{Geiser1991}%
  \BibitemOpen
  \bibfield  {author} {\bibinfo {author} {\bibfnamefont {U.}~\bibnamefont
  {Geiser}}, \bibinfo {author} {\bibfnamefont {H.~H.}\ \bibnamefont {Wang}},
  \bibinfo {author} {\bibfnamefont {K.~D.}\ \bibnamefont {Carlson}}, \bibinfo
  {author} {\bibfnamefont {J.~M.}\ \bibnamefont {Williams}}, \bibinfo {author}
  {\bibfnamefont {H.~A.}\ \bibnamefont {Charlier}}, \bibinfo {author}
  {\bibfnamefont {J.~E.}\ \bibnamefont {Heindl}}, \bibinfo {author}
  {\bibfnamefont {G.~A.}\ \bibnamefont {Yaconi}}, \bibinfo {author}
  {\bibfnamefont {B.~J.}\ \bibnamefont {Love}},\ and\ \bibinfo {author}
  {\bibfnamefont {M.~W.}\ \bibnamefont {Lathrop}},\ }\bibfield  {title}
  {\bibinfo {title} {Superconductivity at 2.8 k and 1.5 kbar in
  $\kappa$-(bedt-ttf)$_2$cu$_2$(cn)$_3$: the first organic superconductor
  containing a polymeric copper cyanide anion},\ }\href
  {https://doi.org/10.1021/ic00012a005} {\bibfield  {journal} {\bibinfo
  {journal} {Inorganic Chemistry}\ }\textbf {\bibinfo {volume} {30}},\ \bibinfo
  {pages} {2586} (\bibinfo {year} {1991})}\BibitemShut {NoStop}%
\bibitem [{\citenamefont {Giannozzi}\ \emph {et~al.}(2017)\citenamefont
  {Giannozzi}, \citenamefont {Andreussi}, \citenamefont {Brumme}, \citenamefont
  {Bunau}, \citenamefont {Buongiorno~Nardelli}, \citenamefont {Calandra},
  \citenamefont {Car}, \citenamefont {Cavazzoni}, \citenamefont {Ceresoli},
  \citenamefont {Cococcioni}, \citenamefont {Colonna}, \citenamefont
  {Carnimeo}, \citenamefont {Dal~Corso}, \citenamefont {de~Gironcoli},
  \citenamefont {Delugas}, \citenamefont {DiStasio}, \citenamefont {Ferretti},
  \citenamefont {Floris}, \citenamefont {Fratesi}, \citenamefont {Fugallo},
  \citenamefont {Gebauer}, \citenamefont {Gerstmann}, \citenamefont {Giustino},
  \citenamefont {Gorni}, \citenamefont {Jia}, \citenamefont {Kawamura},
  \citenamefont {Ko}, \citenamefont {Kokalj}, \citenamefont
  {K{\"u}{\c{c}}{\"u}kbenli}, \citenamefont {Lazzeri}, \citenamefont {Marsili},
  \citenamefont {Marzari}, \citenamefont {Mauri}, \citenamefont {Nguyen},
  \citenamefont {Nguyen}, \citenamefont {Otero-de-la Roza}, \citenamefont
  {Paulatto}, \citenamefont {Ponc{\'e}}, \citenamefont {Rocca}, \citenamefont
  {Sabatini}, \citenamefont {Santra}, \citenamefont {Schlipf}, \citenamefont
  {Seitsonen}, \citenamefont {Smogunov}, \citenamefont {Timrov}, \citenamefont
  {Thonhauser}, \citenamefont {Umari}, \citenamefont {Vast}, \citenamefont
  {Wu},\ and\ \citenamefont {Baroni}}]{Giannozzi2017}%
  \BibitemOpen
  \bibfield  {author} {\bibinfo {author} {\bibfnamefont {P.}~\bibnamefont
  {Giannozzi}}, \bibinfo {author} {\bibfnamefont {O.}~\bibnamefont
  {Andreussi}}, \bibinfo {author} {\bibfnamefont {T.}~\bibnamefont {Brumme}},
  \bibinfo {author} {\bibfnamefont {O.}~\bibnamefont {Bunau}}, \bibinfo
  {author} {\bibfnamefont {M.}~\bibnamefont {Buongiorno~Nardelli}}, \bibinfo
  {author} {\bibfnamefont {M.}~\bibnamefont {Calandra}}, \bibinfo {author}
  {\bibfnamefont {R.}~\bibnamefont {Car}}, \bibinfo {author} {\bibfnamefont
  {C.}~\bibnamefont {Cavazzoni}}, \bibinfo {author} {\bibfnamefont
  {D.}~\bibnamefont {Ceresoli}}, \bibinfo {author} {\bibfnamefont
  {M.}~\bibnamefont {Cococcioni}}, \bibinfo {author} {\bibfnamefont
  {N.}~\bibnamefont {Colonna}}, \bibinfo {author} {\bibfnamefont
  {I.}~\bibnamefont {Carnimeo}}, \bibinfo {author} {\bibfnamefont
  {A.}~\bibnamefont {Dal~Corso}}, \bibinfo {author} {\bibfnamefont
  {S.}~\bibnamefont {de~Gironcoli}}, \bibinfo {author} {\bibfnamefont
  {P.}~\bibnamefont {Delugas}}, \bibinfo {author} {\bibfnamefont {R.~A.}\
  \bibnamefont {DiStasio}}, \bibinfo {author} {\bibfnamefont {A.}~\bibnamefont
  {Ferretti}}, \bibinfo {author} {\bibfnamefont {A.}~\bibnamefont {Floris}},
  \bibinfo {author} {\bibfnamefont {G.}~\bibnamefont {Fratesi}}, \bibinfo
  {author} {\bibfnamefont {G.}~\bibnamefont {Fugallo}}, \bibinfo {author}
  {\bibfnamefont {R.}~\bibnamefont {Gebauer}}, \bibinfo {author} {\bibfnamefont
  {U.}~\bibnamefont {Gerstmann}}, \bibinfo {author} {\bibfnamefont
  {F.}~\bibnamefont {Giustino}}, \bibinfo {author} {\bibfnamefont
  {T.}~\bibnamefont {Gorni}}, \bibinfo {author} {\bibfnamefont
  {J.}~\bibnamefont {Jia}}, \bibinfo {author} {\bibfnamefont {M.}~\bibnamefont
  {Kawamura}}, \bibinfo {author} {\bibfnamefont {H.-Y.}\ \bibnamefont {Ko}},
  \bibinfo {author} {\bibfnamefont {A.}~\bibnamefont {Kokalj}}, \bibinfo
  {author} {\bibfnamefont {E.}~\bibnamefont {K{\"u}{\c{c}}{\"u}kbenli}},
  \bibinfo {author} {\bibfnamefont {M.}~\bibnamefont {Lazzeri}}, \bibinfo
  {author} {\bibfnamefont {M.}~\bibnamefont {Marsili}}, \bibinfo {author}
  {\bibfnamefont {N.}~\bibnamefont {Marzari}}, \bibinfo {author} {\bibfnamefont
  {F.}~\bibnamefont {Mauri}}, \bibinfo {author} {\bibfnamefont {N.~L.}\
  \bibnamefont {Nguyen}}, \bibinfo {author} {\bibfnamefont {H.-V.}\
  \bibnamefont {Nguyen}}, \bibinfo {author} {\bibfnamefont {A.}~\bibnamefont
  {Otero-de-la Roza}}, \bibinfo {author} {\bibfnamefont {L.}~\bibnamefont
  {Paulatto}}, \bibinfo {author} {\bibfnamefont {S.}~\bibnamefont {Ponc{\'e}}},
  \bibinfo {author} {\bibfnamefont {D.}~\bibnamefont {Rocca}}, \bibinfo
  {author} {\bibfnamefont {R.}~\bibnamefont {Sabatini}}, \bibinfo {author}
  {\bibfnamefont {B.}~\bibnamefont {Santra}}, \bibinfo {author} {\bibfnamefont
  {M.}~\bibnamefont {Schlipf}}, \bibinfo {author} {\bibfnamefont {A.~P.}\
  \bibnamefont {Seitsonen}}, \bibinfo {author} {\bibfnamefont {A.}~\bibnamefont
  {Smogunov}}, \bibinfo {author} {\bibfnamefont {I.}~\bibnamefont {Timrov}},
  \bibinfo {author} {\bibfnamefont {T.}~\bibnamefont {Thonhauser}}, \bibinfo
  {author} {\bibfnamefont {P.}~\bibnamefont {Umari}}, \bibinfo {author}
  {\bibfnamefont {N.}~\bibnamefont {Vast}}, \bibinfo {author} {\bibfnamefont
  {X.}~\bibnamefont {Wu}},\ and\ \bibinfo {author} {\bibfnamefont
  {S.}~\bibnamefont {Baroni}},\ }\bibfield  {title} {\bibinfo {title}
  {{Advanced capabilities for materials modelling with Quantum ESPRESSO}},\
  }\href {https://doi.org/10.1088/1361-648X/aa8f79} {\bibfield  {journal}
  {\bibinfo  {journal} {Journal of Physics: Condensed Matter}\ }\textbf
  {\bibinfo {volume} {29}},\ \bibinfo {pages} {465901} (\bibinfo {year}
  {2017})}\BibitemShut {NoStop}%
\bibitem [{\citenamefont {Perdew}\ \emph {et~al.}(1996)\citenamefont {Perdew},
  \citenamefont {Burke},\ and\ \citenamefont {Ernzerhof}}]{Perdew1996}%
  \BibitemOpen
  \bibfield  {author} {\bibinfo {author} {\bibfnamefont {J.~P.}\ \bibnamefont
  {Perdew}}, \bibinfo {author} {\bibfnamefont {K.}~\bibnamefont {Burke}},\ and\
  \bibinfo {author} {\bibfnamefont {M.}~\bibnamefont {Ernzerhof}},\ }\bibfield
  {title} {\bibinfo {title} {{Generalized Gradient Approximation Made
  Simple}},\ }\href {https://doi.org/10.1103/PhysRevLett.77.3865} {\bibfield
  {journal} {\bibinfo  {journal} {Physical Review Letters}\ }\textbf {\bibinfo
  {volume} {77}},\ \bibinfo {pages} {3865} (\bibinfo {year}
  {1996})}\BibitemShut {NoStop}%
\bibitem [{\citenamefont {Hamann}(2013)}]{Hamann2013}%
  \BibitemOpen
  \bibfield  {author} {\bibinfo {author} {\bibfnamefont {D.~R.}\ \bibnamefont
  {Hamann}},\ }\bibfield  {title} {\bibinfo {title} {{Optimized norm-conserving
  Vanderbilt pseudopotentials}},\ }\href
  {https://doi.org/10.1103/PhysRevB.88.085117} {\bibfield  {journal} {\bibinfo
  {journal} {Physical Review B}\ }\textbf {\bibinfo {volume} {88}},\ \bibinfo
  {pages} {085117} (\bibinfo {year} {2013})}\BibitemShut {NoStop}%
\bibitem [{\citenamefont {Schlipf}\ and\ \citenamefont
  {Gygi}(2015)}]{Schlipf2015}%
  \BibitemOpen
  \bibfield  {author} {\bibinfo {author} {\bibfnamefont {M.}~\bibnamefont
  {Schlipf}}\ and\ \bibinfo {author} {\bibfnamefont {F.}~\bibnamefont {Gygi}},\
  }\bibfield  {title} {\bibinfo {title} {{Optimization algorithm for the
  generation of ONCV pseudopotentials}},\ }\href
  {https://doi.org/10.1016/j.cpc.2015.05.011} {\bibfield  {journal} {\bibinfo
  {journal} {Computer Physics Communications}\ }\textbf {\bibinfo {volume}
  {196}},\ \bibinfo {pages} {36} (\bibinfo {year} {2015})}\BibitemShut
  {NoStop}%
\bibitem [{\citenamefont {Marzari}\ and\ \citenamefont
  {Vanderbilt}(1997)}]{Marzari1997}%
  \BibitemOpen
  \bibfield  {author} {\bibinfo {author} {\bibfnamefont {N.}~\bibnamefont
  {Marzari}}\ and\ \bibinfo {author} {\bibfnamefont {D.}~\bibnamefont
  {Vanderbilt}},\ }\bibfield  {title} {\bibinfo {title} {{Maximally localized
  generalized Wannier functions for composite energy bands}},\ }\href
  {https://doi.org/10.1103/PhysRevB.56.12847} {\bibfield  {journal} {\bibinfo
  {journal} {Physical Review B}\ }\textbf {\bibinfo {volume} {56}},\ \bibinfo
  {pages} {12847} (\bibinfo {year} {1997})}\BibitemShut {NoStop}%
\bibitem [{\citenamefont {Souza}\ \emph {et~al.}(2001)\citenamefont {Souza},
  \citenamefont {Marzari},\ and\ \citenamefont {Vanderbilt}}]{Souza2001}%
  \BibitemOpen
  \bibfield  {author} {\bibinfo {author} {\bibfnamefont {I.}~\bibnamefont
  {Souza}}, \bibinfo {author} {\bibfnamefont {N.}~\bibnamefont {Marzari}},\
  and\ \bibinfo {author} {\bibfnamefont {D.}~\bibnamefont {Vanderbilt}},\
  }\bibfield  {title} {\bibinfo {title} {{Maximally localized Wannier functions
  for entangled energy bands}},\ }\href
  {https://doi.org/10.1103/PhysRevB.65.035109} {\bibfield  {journal} {\bibinfo
  {journal} {Physical Review B}\ }\textbf {\bibinfo {volume} {65}},\ \bibinfo
  {pages} {035109} (\bibinfo {year} {2001})}\BibitemShut {NoStop}%
\bibitem [{\citenamefont {Nakamura}\ \emph {et~al.}(2021)\citenamefont
  {Nakamura}, \citenamefont {Yoshimoto}, \citenamefont {Nomura}, \citenamefont
  {Tadano}, \citenamefont {Kawamura}, \citenamefont {Kosugi}, \citenamefont
  {Yoshimi}, \citenamefont {Misawa},\ and\ \citenamefont
  {Motoyama}}]{Nakamura2021RESPACK}%
  \BibitemOpen
  \bibfield  {author} {\bibinfo {author} {\bibfnamefont {K.}~\bibnamefont
  {Nakamura}}, \bibinfo {author} {\bibfnamefont {Y.}~\bibnamefont {Yoshimoto}},
  \bibinfo {author} {\bibfnamefont {Y.}~\bibnamefont {Nomura}}, \bibinfo
  {author} {\bibfnamefont {T.}~\bibnamefont {Tadano}}, \bibinfo {author}
  {\bibfnamefont {M.}~\bibnamefont {Kawamura}}, \bibinfo {author}
  {\bibfnamefont {T.}~\bibnamefont {Kosugi}}, \bibinfo {author} {\bibfnamefont
  {K.}~\bibnamefont {Yoshimi}}, \bibinfo {author} {\bibfnamefont
  {T.}~\bibnamefont {Misawa}},\ and\ \bibinfo {author} {\bibfnamefont
  {Y.}~\bibnamefont {Motoyama}},\ }\bibfield  {title} {\bibinfo {title}
  {{RESPACK: An ab initio tool for derivation of effective low-energy model of
  material}},\ }\href {https://doi.org/10.1016/j.cpc.2020.107781} {\bibfield
  {journal} {\bibinfo  {journal} {Computer Physics Communications}\ }\textbf
  {\bibinfo {volume} {261}},\ \bibinfo {pages} {107781} (\bibinfo {year}
  {2021})}\BibitemShut {NoStop}%
\bibitem [{\citenamefont {Shapley}(1953)}]{Shapley1953}%
  \BibitemOpen
  \bibfield  {author} {\bibinfo {author} {\bibfnamefont {L.~S.}\ \bibnamefont
  {Shapley}},\ }\bibfield  {title} {\bibinfo {title} {A value for {$n$}-person
  games},\ }in\ \href {https://doi.org/10.1515/9781400881970-018} {\emph
  {\bibinfo {booktitle} {Contributions to the Theory of Games, Volume II}}},\
  \bibinfo {editor} {edited by\ \bibinfo {editor} {\bibfnamefont {H.~W.}\
  \bibnamefont {Kuhn}}\ and\ \bibinfo {editor} {\bibfnamefont {A.~W.}\
  \bibnamefont {Tucker}}}\ (\bibinfo  {publisher} {Princeton University
  Press},\ \bibinfo {address} {Princeton},\ \bibinfo {year} {1953})\ pp.\
  \bibinfo {pages} {307--318}\BibitemShut {NoStop}%
\bibitem [{\citenamefont {Kanno}\ \emph {et~al.}(2021)\citenamefont {Kanno},
  \citenamefont {Tada}, \citenamefont {Utsumi}, \citenamefont {Nakamura},\ and\
  \citenamefont {Hosono}}]{Kanno2021}%
  \BibitemOpen
  \bibfield  {author} {\bibinfo {author} {\bibfnamefont {S.}~\bibnamefont
  {Kanno}}, \bibinfo {author} {\bibfnamefont {T.}~\bibnamefont {Tada}},
  \bibinfo {author} {\bibfnamefont {T.}~\bibnamefont {Utsumi}}, \bibinfo
  {author} {\bibfnamefont {K.}~\bibnamefont {Nakamura}},\ and\ \bibinfo
  {author} {\bibfnamefont {H.}~\bibnamefont {Hosono}},\ }\bibfield  {title}
  {\bibinfo {title} {Electronic correlation strength of inorganic electrides
  from first principles},\ }\href {https://doi.org/10.1021/acs.jpclett.1c03637}
  {\bibfield  {journal} {\bibinfo  {journal} {The Journal of Physical Chemistry
  Letters}\ }\textbf {\bibinfo {volume} {12}},\ \bibinfo {pages} {12020}
  (\bibinfo {year} {2021})}\BibitemShut {NoStop}%
\bibitem [{\citenamefont {Honerkamp}\ \emph {et~al.}(2018)\citenamefont
  {Honerkamp}, \citenamefont {Shinaoka}, \citenamefont {Assaad},\ and\
  \citenamefont {Werner}}]{Honerkamp2018}%
  \BibitemOpen
  \bibfield  {author} {\bibinfo {author} {\bibfnamefont {C.}~\bibnamefont
  {Honerkamp}}, \bibinfo {author} {\bibfnamefont {H.}~\bibnamefont {Shinaoka}},
  \bibinfo {author} {\bibfnamefont {F.~F.}\ \bibnamefont {Assaad}},\ and\
  \bibinfo {author} {\bibfnamefont {P.}~\bibnamefont {Werner}},\ }\bibfield
  {title} {\bibinfo {title} {{Limitations of constrained random phase
  approximation downfolding}},\ }\href
  {https://doi.org/10.1103/PhysRevB.98.235151} {\bibfield  {journal} {\bibinfo
  {journal} {Physical Review B}\ }\textbf {\bibinfo {volume} {98}},\ \bibinfo
  {pages} {235151} (\bibinfo {year} {2018})}\BibitemShut {NoStop}%
\bibitem [{\citenamefont {Kinza}\ and\ \citenamefont
  {Honerkamp}(2015)}]{Kinza2015}%
  \BibitemOpen
  \bibfield  {author} {\bibinfo {author} {\bibfnamefont {M.}~\bibnamefont
  {Kinza}}\ and\ \bibinfo {author} {\bibfnamefont {C.}~\bibnamefont
  {Honerkamp}},\ }\bibfield  {title} {\bibinfo {title} {Low-energy effective
  interactions beyond the constrained random-phase approximation by the
  functional renormalization group},\ }\href
  {https://doi.org/10.1103/PhysRevB.92.045113} {\bibfield  {journal} {\bibinfo
  {journal} {Physical Review B}\ }\textbf {\bibinfo {volume} {92}},\ \bibinfo
  {pages} {045113} (\bibinfo {year} {2015})}\BibitemShut {NoStop}%
\bibitem [{\citenamefont {Shinaoka}\ \emph {et~al.}(2015)\citenamefont
  {Shinaoka}, \citenamefont {Troyer},\ and\ \citenamefont
  {Werner}}]{Shinaoka2015}%
  \BibitemOpen
  \bibfield  {author} {\bibinfo {author} {\bibfnamefont {H.}~\bibnamefont
  {Shinaoka}}, \bibinfo {author} {\bibfnamefont {M.}~\bibnamefont {Troyer}},\
  and\ \bibinfo {author} {\bibfnamefont {P.}~\bibnamefont {Werner}},\
  }\bibfield  {title} {\bibinfo {title} {Accuracy of downfolding based on the
  constrained random-phase approximation},\ }\href
  {https://doi.org/10.1103/PhysRevB.91.245156} {\bibfield  {journal} {\bibinfo
  {journal} {Physical Review B}\ }\textbf {\bibinfo {volume} {91}},\ \bibinfo
  {pages} {245156} (\bibinfo {year} {2015})}\BibitemShut {NoStop}%
\bibitem [{\citenamefont {L{\"o}wdin}(1951)}]{Lowdin1951}%
  \BibitemOpen
  \bibfield  {author} {\bibinfo {author} {\bibfnamefont {P.-O.}\ \bibnamefont
  {L{\"o}wdin}},\ }\bibfield  {title} {\bibinfo {title} {A note on the
  quantum-mechanical perturbation theory},\ }\href
  {https://doi.org/10.1063/1.1748067} {\bibfield  {journal} {\bibinfo
  {journal} {The Journal of Chemical Physics}\ }\textbf {\bibinfo {volume}
  {19}},\ \bibinfo {pages} {1396} (\bibinfo {year} {1951})}\BibitemShut
  {NoStop}%
\bibitem [{\citenamefont {L{\"o}wdin}(1962)}]{Lowdin1962}%
  \BibitemOpen
  \bibfield  {author} {\bibinfo {author} {\bibfnamefont {P.-O.}\ \bibnamefont
  {L{\"o}wdin}},\ }\bibfield  {title} {\bibinfo {title} {Studies in
  perturbation theory. {IV}. solution of eigenvalue problem by projection
  operator formalism},\ }\href {https://doi.org/10.1063/1.1724312} {\bibfield
  {journal} {\bibinfo  {journal} {Journal of Mathematical Physics}\ }\textbf
  {\bibinfo {volume} {3}},\ \bibinfo {pages} {969} (\bibinfo {year}
  {1962})}\BibitemShut {NoStop}%
\bibitem [{\citenamefont {L{\"o}wdin}(1950)}]{Lowdin1950}%
  \BibitemOpen
  \bibfield  {author} {\bibinfo {author} {\bibfnamefont {P.-O.}\ \bibnamefont
  {L{\"o}wdin}},\ }\bibfield  {title} {\bibinfo {title} {On the
  non-orthogonality problem connected with the use of atomic wave functions in
  the theory of molecules and crystals},\ }\href
  {https://doi.org/10.1063/1.1747632} {\bibfield  {journal} {\bibinfo
  {journal} {The Journal of Chemical Physics}\ }\textbf {\bibinfo {volume}
  {18}},\ \bibinfo {pages} {365} (\bibinfo {year} {1950})}\BibitemShut
  {NoStop}%
\end{thebibliography}%

\end{document}